\documentclass[10pt,twocolumn,preprintnumbers, amssymb,amsmath,aps,prd,nofootinbib,superscriptaddress,showpacs,floatfix]{revtex4-1}

\usepackage{amsmath,amssymb,mathtools,bm,bbm,physics}
\usepackage{graphicx}
\usepackage{url}
\usepackage{comment}

\newcommand{\asbar}{\bar{\alpha}_s}
\newcommand{\FO}{\mathrm{FO}}
\newcommand{\NLO}{\mathrm{NLO}}

\newcommand{\NNLL}{\mathrm{NNLL}}
\newcommand{\res}{\mathrm{res}}
\newcommand{\Sbar}{\bar{S}}
\newcommand{\oo}{\order}
\newcommand{\vx}{\vb{x}}
\newcommand{\vy}{\vb{y}}
\newcommand{\vz}{\vb{z}}
\renewcommand{\vu}{\vb{u}}

\newcommand{\pe}{\partial_\eta}

\begin{document}

\title{Nonlinear resummation of the NLO Balitsky–Kovchegov equation}

\author{Wei Qi}
\email{qi.673@osu.edu}
\affiliation{Department of Physics, The Ohio State University, Columbus, OH 43210, USA}

\author{Bo-Wen Xiao}
\email{xiaobowen@cuhk.edu.cn}
\affiliation{School of Science and Engineering, The Chinese University of Hong Kong (Shenzhen), Longgang, Shenzhen, 518172, Guangdong, P.R. China}
\affiliation{South China Center for Particle and Nuclear Physics, Southern Center for Nuclear-Science Theory (SCNT), Institute of Modern Physics, Chinese Academy of Sciences, Huizhou 516000, China}

\begin{abstract}

The next-to-leading-order (NLO) Balitsky-Kovchegov equation is a long-awaited key ingredient for precision small-$x$ phenomenology, but large transverse logarithms destabilize its fixed-order evolution. We systematically resum double and single collinear logarithms through rapidity shifts of the daughter dipoles in target rapidity. This construction recovers the nonlinear dipole structure of the NLO two-dipole contribution, leaving the matched remainder free of logarithmic enhancement at the full nonlinear level. In the dilute limit, the resummed kernel exactly reproduces the all-order leading and
next-to-leading collinear logarithms of collinearly improved BFKL evolution.
Numerical solutions exhibit sustained stability and physically bounded
dipole amplitudes. Together, these results establish a theoretically
controlled and numerically robust NLO evolution, setting the stage for precision small-$x$ phenomenology at the EIC and LHC.

\end{abstract}

\maketitle

\textit{Introduction.---} 
The behavior of QCD scattering amplitudes at high energies, or equivalently at
small values of Bjorken $x$, has been a central problem of perturbative QCD for several decades. When the center-of-mass energy is much larger than all other scales of the process, large logarithms
$\alpha_s \ln(1/x)$ appear at every order of perturbation theory, and fixed-order expansions no longer converge. Resumming these logarithms to all orders at
leading-logarithmic (LL) accuracy gives the Balitsky-Fadin-Kuraev-Lipatov
(BFKL) equation~\cite{Fadin:1975cb,Kuraev:1976ge,Kuraev:1977fs,Balitsky:1978ic}. It describes the rapidity evolution of the unintegrated gluon distribution, or equivalently of the color-dipole scattering amplitude~\cite{Mueller:1993rr}, predicting a rapid small-$x$ rise of the gluon density. This is qualitatively consistent with HERA data, though steeper than observed at realistic couplings.

The next-to-leading-order (NLO) corrections~\cite{Fadin:1998py,Ciafaloni:1998gs} to the BFKL kernel are found to be so large and negative that they can turn the intercept negative. This instability originates from large double and single transverse logarithms in the NLO BFKL kernel, which require all-order resummation. The resulting collinearly improved small-$x$ framework, which resums these logarithms at next-to-leading-logarithmic (NLL) accuracy, was developed by Ciafaloni, Colferai, Salam, and Sta\'sto~\cite{Salam:1998tj,Ciafaloni:1999yw,Ciafaloni:2003rd,Salam:1999cn}. This framework stabilizes the evolution, lowers the effective intercept to reasonable values, and has been applied to collider phenomenology (see, for example,~\cite{Marquet:2007xx}).

At high energy and high gluon density, the linear BFKL equation must be supplemented by nonlinear effects from gluon recombination and multiple scattering, which tame the growth of scattering amplitudes, restore unitarity, and give rise to gluon saturation. This phenomenon of gluon saturation was first anticipated by Gribov, Levin, and Ryskin~\cite{Gribov:1983ivg} and by Mueller and
Qiu~\cite{Mueller:1985wy}. A widely used nonlinear evolution equation is the Balitsky-Kovchegov (BK)
equation~\cite{Balitsky:1995ub,Kovchegov:1999yj,Kovchegov:1999ua}, which is derived from Balitsky's hierarchy, or equivalently from
Mueller's dipole picture~\cite{Mueller:1993rr} for scattering on a large nucleus. The
BK equation reduces to BFKL in the dilute regime and generates a dynamical
saturation scale $Q_s(x)$ in the dense regime. With the running-coupling
corrections derived by Balitsky~\cite{Balitsky:2006wa} and by Kovchegov and
Weigert~\cite{Kovchegov:2006vj}, the running-coupling BK equation (rcBK) has become a standard tool~\cite{Albacete:2007yr,Albacete:2009fh} for small-$x$
phenomenology. Applications include deep-inelastic scattering (DIS) at HERA,
forward particle production in proton--nucleus collisions at RHIC and the
LHC, and predictions for the Electron--Ion Collider
(EIC)~\cite{Boer:2011fh,Accardi:2012qut,AbdulKhalek:2021gbh}. The color glass condensate (CGC) effective theory provides a broad and unified framework for describing dense gluon fields and their small-$x$ evolution~\cite{McLerran:1993ni,McLerran:1993ka,Jalilian-Marian:1997qno,Jalilian-Marian:1997jhx,Iancu:2000hn,Ferreiro:2001qy,Gelis:2010nm,Kovchegov:2012mbw,Iancu:2026jlb}.

The precision expected at the EIC and in forward-rapidity measurements at the LHC calls for small-$x$ phenomenology at full NLO accuracy. Over the past two decades, NLO impact factors and cross sections have been computed for several key observables, including inclusive and diffractive DIS~\cite{Balitsky:2010ze,Beuf:2016wdz,Boussarie:2016bkq,Beuf:2017bpd,Hanninen:2017ddy,Beuf:2020dxl,Hanninen:2022gje,Beuf:2021qqa,Beuf:2022kyp,Beuf:2022ndu,Beuf:2024msh,Casuga:2025etc}, semi-inclusive DIS~\cite{Bergabo:2022zhe,Bergabo:2024ivx,Altinoluk:2025dwd,Casuga:2026xxt}, forward single-inclusive hadron production in $pA$ collisions~\cite{Chirilli:2011km,Chirilli:2012jd,Stasto:2013cha,Watanabe:2015tja,Iancu:2016vyg,Shi:2021hwx,Altinoluk:2014eka,Kang:2014lha,Ducloue:2016shw,Ducloue:2017mpb,Ducloue:2017dit,Liu:2019iml,Liu:2020mpy,Mantysaari:2023vfh,Altinoluk:2023hfz}, and dijet and dihadron production~\cite{Boussarie:2019ero,Caucal:2021ent,Taels:2022tza,Iancu:2022gpw,Caucal:2022ulg,Caucal:2023nci,Caucal:2023fsf,Bergabo:2022tcu,Fucilla:2022wcg,Bergabo:2023wed,Fucilla:2023mkl,Altinoluk:2023qfr}. A consistent NLO framework requires combining these calculations with small-$x$ evolution at the same accuracy. Here, we focus on the NLO BK equation derived by Balitsky and Chirilli~\cite{Balitsky:2007feb}. More general evolution equations and rapidity prescriptions have
also been developed for Wilson-line operators~\cite{Balitsky:2010jf, Balitsky:2013fea,Kovner:2013ona,Kovner:2014xia,Kovner:2014lca,Lappi:2020srm,Kovner:2023vsy,Balitsky:2024xvi,Kang:2026zxd}. A numerically stable, theoretically controlled, and positivity-preserving solution of the NLO BK evolution brings a fully consistent NLO small-$x$ program within reach.

As in NLO BFKL, large transverse logarithms also destabilize the evolution generated by the fixed-order NLO BK equation and can lead to unphysical behavior~\cite{Lappi:2015fma,Cepila:2024qge}. Proposed remidies include kinematic constraints, collinear improvements in projectile rapidity, and changes of operator basis~\cite{Motyka:2009gi,Avsar:2011ds,Beuf:2014uia,Iancu:2015vea,Iancu:2015joa,Hatta:2016ujq,Lappi:2016fmu,Deak:2019wms,Boussarie:2025mzh,Boussarie:2025bpq,Kovner:2026qfm}. Most importantly, Duclou\'e, Iancu, Mueller, Soyez, and
Triantafyllopoulos (DIMST)~\cite{Ducloue:2019ezk} formulated the evolution in target rapidity $\eta=\ln[1/x]$, the natural variable for small-$x$
phenomenology. Their prescription shifts the rapidities of the real daughter dipoles to
resum double logarithms and retains single logarithms at fixed order in the matched equation. A complementary approach resums single logarithms phenomenologically through a
multiplicative kernel factor~\cite{Iancu:2015joa,Ducloue:2019jmy}. While this factor cancels the single logarithm in the dilute limit, removing the remaining logarithm in the saturation regime also requires matching the nonlinear structure of the NLO contribution.

In this work, we closely follow the DIMST prescription~\cite{Ducloue:2019ezk} for the target-rapidity formulation and NLO matching, with one important modification: we add a single-logarithmic contribution to each daughter-dipole shift. This extension resums double, single, and running-coupling logarithms and reproduces the nonlinear dipole structure of the NLO double-transverse-integral (DTI) term, which involves two transverse integrals. Therefore, all the above logarithmic enhancements cancel in the matched remainder, both linearly and nonlinearly. In the dilute limit, the resummed kernel reproduces the all-order LL and NLL collinear logarithms of the improved NLO BFKL equation~\cite{Salam:1998tj,Ciafaloni:1999yw,Ciafaloni:2003rd,Salam:1999cn}. Numerical solutions show that the joint resummation is robust and ready for small-$x$ phenomenology at NLO.

The paper is organized as follows. First, we present the rapidity-shift resummation and the matched evolution equation; we then demonstrate the cancellation of large logarithmic
terms in the remainder, both in Mellin space and at the nonlinear level, and comment on the next-to-leading logarithmic (NLL) accuracy of the resummed kernel. Numerical
results are presented before our conclusions. Technical details and the extension including $N_f$ massless quark flavors are given in the appendices.

\textit{Resummation via rapidity shift.---}
In the main text we consider pure gluodynamics ($N_f=0$) in the
large-$N_c$ limit. Appendix~\ref{app:nf} includes massless quarks.
Following Ref.~\cite{Ducloue:2019ezk}, we work with the target rapidity $\eta \equiv Y-\rho$, where $Y$ is the projectile rapidity, $\rho \equiv \ln[1/((\vx-\vy)^2 Q_0^2)]$ with $Q_0$ a fixed reference scale, and denote $\Sbar_{xy}(\eta)\equiv S_{xy}(\eta+\rho)$. In the fixed-order NLO BK equation~\cite{Balitsky:2007feb}, the large logarithmic contributions consist of running-coupling corrections, double-logarithmic (DL) terms, and DGLAP single-logarithmic (SL) terms from the $g \to gg$ splitting kernel. For instance, in the dilute regime $r^2Q_s^2\ll1$, integrating
over daughter dipole sizes between $r$ and $1/Q_s$ generates
negative DL and SL corrections to the evolution in projectile
rapidity $Y$, of relative order $\asbar\ln^2[1/(r^2Q_s^2)]$
and $\asbar\ln[1/(r^2Q_s^2)]$, respectively~\cite{Iancu:2015joa,Iancu:2026jlb}. To resum these logarithms, we construct an all-order evolution equation whose NLO expansion yields counterterms canceling the logarithmic singularities of the fixed-order NLO BK equation, and verify that it reproduces the exact NLL structure.

In Mellin space, the collinear improved BFKL evolution at NLL accuracy gives the following pole shift~\cite{Salam:1998tj, Ciafaloni:1999yw, Ciafaloni:2003rd}
\begin{equation}
      \omega =  \frac{\asbar}{\gamma} \to \frac{\asbar}{\gamma + \omega + A_1\asbar},
\end{equation}
which removes the singularity as $\gamma \to 0$. Here $\asbar=\alpha_s N_c/\pi$, $\gamma$ is conjugate to the logarithm of the dipole size
squared and $\omega$ is conjugate to $\eta$. Solving for $\omega$ generates a tower of odd- and even-order poles,
\begin{equation}
\omega(\gamma) = \frac{\asbar}{\gamma} - \asbar^2\!\left(\frac{1}{\gamma^3} + \frac{A_1}{\gamma^2}\right) + \asbar^3\!\left(\frac{2}{\gamma^5} + \frac{3A_1}{\gamma^4}\right) + \cdots,
\label{eq:bfkl-tower}
\end{equation}
corresponding to the all-order LL ($\asbar^n/\gamma^{2n-1}$) and NLL ($A_1\asbar^n/\gamma^{2n-2}$) series, respectively. In coordinate space, such a pole shift in Mellin space corresponds to a rapidity shift $\eta \to \eta - \Delta$~\cite{Ducloue:2019ezk}. Because NLO BK resummation must reproduce NLO BFKL resummation upon linearization, it is natural to resum single logarithms in the same manner as double logarithms through a rapidity shift. 

To illustrate the nonlinear structure of the NLO BK equation, we suppress transverse coordinates and kernels and write $S \equiv S(\eta)$. With the LO BK equation written as $\pe S \sim \asbar (S^2-S)$, the shift operation gives
\begin{equation}
        S(\eta-\Delta) = e^{-\Delta \pe} S \simeq S- \Delta \pe S \sim S-\asbar \Delta (S^2-S).
\end{equation}
Since $\Delta$ always enters together with $\pe \sim \oo{\asbar}$, each rapidity derivative introduces one power of $\asbar$ in the
formal expansion at fixed transverse coordinates. Delaying both
daughters and keeping the virtual term local gives
\begin{equation}
       S(\eta-\Delta) S(\eta-\Delta) - S(\eta) \sim (S^2-S) - 2\asbar \Delta (S^3-S^2).
\end{equation}
The second term has the same schematic $S^3-S^2$ structure as the DTI term in the NLO BK equation. Establishing a cancellation also requires matching the
transverse weights and the arguments of the three dipoles. The explicit derivation is given in Appendices~\ref{app:matched} and~\ref{app:res}.

We jointly resum double and single logarithms together through a single rapidity shift applied to each daughter dipole. For a daughter dipole $(\vb a,\vb b)$ generated by a parent dipole $(\vx,\vy)$ of size $r\equiv|\vx-\vy|$, we define
\begin{equation}
  \Delta_{ab;r}\equiv\delta_{ab;r}+c_{ab;r},
\end{equation}
where the DL shift is~\cite{Ducloue:2019ezk}
\begin{equation}
  \delta_{ab;r}=\max\left\{0,\ \ln\frac{r^2}{(\vb a-\vb b)^2}\right\},
\end{equation}
and the SL shift is
\begin{equation}
  c_{ab;r}=A_1\left[1-\min\left\{\frac{(\vb a-\vb b)^2}{r^2},\ \frac{r^2}{(\vb a-\vb b)^2}\right\}\right].
\end{equation}
In the pure-glue limit considered here, with the convention of Ref.~\cite{Ciafaloni:1998iv,Iancu:2015joa}, the one-loop DGLAP coefficient and the one-loop $\beta$-function coefficient coincide, $A_1=\bar b=11/12$. The shift $c_{ab;r}$ vanishes when the daughter and parent have equal sizes and tends to $A_1$ when $(\vb{a}-\vb{b})^2$ and $r^2$ are strongly ordered. This choice of $c_{ab;r}$ is not unique. Any other shift that generates the simple poles $A_1\bigl[1/\gamma + 1/(1-\gamma)\bigr]$ upon Mellin transformation with the LO kernel gives the same linearized NLO double poles and is equally admissible, although its finite terms and higher-order predictions can differ.

After including the Balitsky running-coupling kernel $K_{\mathrm{rc}}^{\mathrm{Bal}}(\vx,\vy,\vz)$ with $\asbar(r^2) \equiv \frac{N_c}{\pi}\,\alpha_s(\mu^2 \sim 1/r^2)$~\cite{Balitsky:2006wa, Balitsky:2007feb}, the resummed part $\left.\pe\Sbar_{xy}\right|_{\res}$ of the evolution equation reads
\begin{equation}
\begin{aligned}
\mathcal F_{\res} &\equiv
\int \dd^2\vz\; K_{\mathrm{rc}}^{\mathrm{Bal}}(\vx,\vy,\vz)
\\
&\quad\times
\Big[
\Sbar_{xz}(\eta-\Delta_{xz;r})
\Sbar_{zy}(\eta-\Delta_{zy;r})
-\Sbar_{xy}(\eta)
\Big].
\end{aligned}
\end{equation}
To avoid double counting, we subtract its expansion through
$\oo{\asbar^2}$, denoted by $\mathcal F_{\res}^{\NLO}$, from the
fixed-order target-rapidity kernel $\mathcal F_{\FO}^{\NLO}$~\cite{Ducloue:2019ezk}.
The matched equation at NLL accuracy is
\begin{equation}
        \pe \Sbar_{xy}(\eta) = \mathcal F_{\mathrm{tot}} 
        \equiv \mathcal F_{\res} + [ \mathcal F_{\FO}^{\NLO}-\mathcal F_{\res}^{\NLO}].  
\end{equation}
Equation~\eqref{eq:app-F-tot} in Appendix~\ref{app:res} gives the
full resummed NLO BK equation in a form ready for \mbox{numerical studies}. 

\textit{Cancellation of enhanced NLO terms.---} Let us first show that the remainder $\mathcal R \equiv \mathcal{F}_{\FO}^{\NLO} - \mathcal{F}_{\res}^{\NLO}$ is free of DL and SL terms. The expansion of Balitsky's kernel reproduces the NLO
running-coupling terms in the same scale convention, so these cancel trivially in the remainder $\mathcal R$. To isolate the transverse logarithms, we linearize the evolution in the dilute limit via $\Sbar_{ab} = 1 - \bar{T}_{ab}$, retain terms linear in $\bar{T}$, insert the Mellin mode $\bar{T}_{ab}(\eta) = e^{\omega \eta} [(\vb{a}-\vb{b})^2 Q_0^2]^\gamma$, and solve for $\omega(\gamma)$. The $\gamma \to 0$ or $1$ limits map transverse logarithms directly to Mellin poles. For example, as $\gamma \to 0$, a triple pole $1/\gamma^3$ corresponds to a double logarithm and a double pole $1/\gamma^2$ to a single logarithm.

In the DL sector, three $\mathcal{O}(\asbar^2)$ terms contribute to the remainder $\mathcal R$: the explicit DL term in the fixed-order $\NLO$ BK, the $Y \to \eta$ rapidity-conversion term, and the $\delta$ shift counterterm. As shown in Ref.~\cite{Ducloue:2019ezk}, the explicit DL term carries a triple pole $-\asbar^2/(1-\gamma)^3$ as $\gamma \to 1$. Changing to the target rapidity introduces the $Y \to \eta$ term, which cancels this pole while generating another triple pole $-\asbar^2/\gamma^3$ as $\gamma \to 0$. The $\delta$ counterterm supplies $+\asbar^2/\gamma^3$ at $\gamma \to 0$, removing the remaining DL singularity. The triple-pole contribution to $\pe \bar{T}_{xy}$ are
\begin{equation*}
\begin{array}{c|cc}
& \gamma \to 0 & \gamma \to 1 \\ \hline
\mathrm{DL} & 0 & -\dfrac{\bar{\alpha}_s^2}{(1-\gamma)^3} \\
Y \to \eta & -\dfrac{\bar{\alpha}_s^2}{\gamma^3} & +\dfrac{\bar{\alpha}_s^2}{(1-\gamma)^3} \\
\delta & +\dfrac{\bar{\alpha}_s^2}{\gamma^3} & 0
\end{array} .
\end{equation*}

The same procedure applies to the SL sector, consisting of the DTI term and the $c$ counterterm. Both contributions are symmetric under $\gamma \leftrightarrow 1-\gamma$, so their singularities at $\gamma \to 0$ and $\gamma \to 1$ are identical. Evaluating the linearized DTI term in Mellin space gives the endpoint expansion
\begin{equation}
\omega_{\text{DTI}}(\gamma) = \asbar^2 \left[ -\frac{A_1}{\gamma^2} + \left(\frac{\pi^2}{12} - \frac{67}{36}\right)\frac{1}{\gamma} + \mathcal{O}(1) \right],
\end{equation}
which has no triple pole but exhibits a single-logarithmic double pole $-A_1\asbar^2/\gamma^2$ (and identically $-A_1\asbar^2/(1-\gamma)^2$ as $\gamma \to 1$). For the $c$ counterterm, the Mellin transform evaluates in closed form to
\begin{align}
        \omega_c(\gamma) 
        &= \asbar^2 A_1 \chi_0(\gamma)\left(\frac{1}{\gamma} + \frac{1}{1-\gamma}\right) \notag \\                  
        &= \asbar^2 A_1 \left[\frac{1}{\gamma^2} + \frac{1}{\gamma} + \mathcal{O}(1)\right],
\end{align}
where $\chi_0(\gamma) = 2\psi(1) - \psi(\gamma) - \psi(1-\gamma)$ is the LO BFKL eigen function. The double poles therefore cancel at both endpoints as shown in the followng table.
\begin{equation*}
\begin{array}{c|cc}
& \gamma \to 0 & \gamma \to 1 \\ \hline
\text{DTI} & -\dfrac{A_1\bar{\alpha}_s^2}{\gamma^2} & -\dfrac{A_1\bar{\alpha}_s^2}{(1-\gamma)^2} \\
c & +\dfrac{A_1\bar{\alpha}_s^2}{\gamma^2} & +\dfrac{A_1\bar{\alpha}_s^2}{(1-\gamma)^2}
\end{array}
\end{equation*}
Simple poles remaining in $\mathcal R$ have no large logarithms. The full derivation is given in Appendices~\ref{app:mellin} and \ref{app:gg}.

The linear cancellation of the poles in Mellin space alone does not
guarantee that the nonlinear remainder is free of large transverse
logarithms, since different $S$-matrix structures can have the same
linearized limit. As emphasized in Ref.~\cite{Ducloue:2019ezk},
resummation at $\gamma\to 1$ (large daughter) matters only at weak scattering,
whereas resummation at $\gamma\to0$ (small daughter) also affects the approach to
saturation. For $\gamma\to1$, both daughters have size $z\gg r$.
The growth of the dilute amplitude, $\bar T(z)\propto z^2$,
compensates the suppression in the BK measure $r^2\dd z^2/z^4$
and makes the integral logarithmic. Saturation cuts off this
growth. For $\gamma\to0$, one daughter has size $z\ll r$ and
the other has size $\simeq r$. The measure $\dd z^2/z^2$ is
itself logarithmic, even when both daughters scatter strongly.

One may therefore linearize the evolution to extract the
logarithmically enhanced terms at $\gamma\to1$. Although the
explicit DL term and the $Y\to\eta$ term have different nonlinear
structures ($S^2-S$ and $S^3-S^2$, respectively), their nonlinear
contributions leave no additional logarithmic enhancement relative
to LO. At $\gamma\to0$, the SL cancellation requires matching
the full nonlinear $S$-matrix structure. In the strongly ordered
region $|\vu-\vz|\ll|\vu-\vy|\ll r$, the DTI term and the $c$
counterterm share the dipole product
\begin{equation}
\Sbar_{xu}\bigl(\Sbar_{uz}\Sbar_{zy}-\Sbar_{uy}\bigr)
\simeq -\Sbar_{xy}\,\Sbar_{uy}\,\bar T_{uz}.
\end{equation}
After integrating over the ordered regions, the coefficients of this
product are $-A_1$ and $+A_1$, respectively. Both terms retain
the factor $\Sbar_{uy}$, so the SL cancellation persists even
when the intermediate dipole scatters strongly. Together with
the running-coupling cancellation, this leaves the matched
remainder $\mathcal{F}_{\FO}^{\NLO}-\mathcal{F}_{\res}^{\NLO}$
free of logarithmic enhancement in both ordered limits
(Appendix~\ref{app:nonlinear-sl-comparison}).

\textit{All-order NLL accuracy.---}We now verify that $\mathcal{F}_{\res}$ reproduces the exact all-order NLL structure of resummed NLO BFKL in the dilute limit. Working at fixed coupling, linearizing $\mathcal{F}_{\res}$ and inserting $\bar{T}_{ab}(\eta) = e^{\omega\eta}[(\vb{a}-\vb{b})^2 Q_0^2]^\gamma$ yields the eigenvalue equation $\omega = \asbar\,\chi(\gamma,\omega)$, where the characteristic function is (see Appendix~\ref{app:chi})
\begin{equation}
\begin{aligned}
\chi(\gamma,\omega)&=2\psi(1)-\psi(1-\gamma)-\psi(\gamma+\omega)\\
&\hspace{-3.8em}+\sum_{n=1}^{\infty}\frac{(-A_1\omega)^n}{n}
\biggl[\frac{\Gamma(\gamma+\omega)}{\Gamma(\gamma+\omega+n)}
+\frac{\Gamma(1-\gamma)}{\Gamma(1-\gamma+n)}\biggr].
\end{aligned}
\end{equation}

In the limit $\gamma \to 0$, keeping only the terms that generates the pole as \(\gamma+\omega\to0\), we obtain
\begin{equation}
\chi (\gamma,\omega) \simeq \frac{e^{-A_1\omega}}{\gamma+\omega}
\end{equation}
At NLL accuracy, arbitrary double-logarithmic insertions are retained while only a single $A_1$ insertion enters. Truncating $e^{-A_1\omega} = 1 - A_1\omega + \oo{A_1^2 \omega^2}$ gives
\begin{equation}
\omega = \asbar\,\frac{1 - A_1\omega}{\gamma+\omega},
\label{eq:s64a}
\end{equation}
or equivalently $\omega = \asbar/\left(\gamma + \omega + A_1\asbar\right)$.
Eq.~\eqref{eq:s64a} is Eq.~(64a) of Ref.~\cite{Salam:1999cn} after converting to its symmetric energy-scale convention, $\gamma_{\rm S}=\gamma+\omega/2$, and noting that Ref.~\cite{Salam:1999cn} defines $A_1=-11/12$, opposite to our convention.

Solving this quadratic equation for the physical positive branch yields
\begin{equation}
\omega(\gamma) = \frac{-(\gamma + A_1\asbar) + \sqrt{(\gamma + A_1\asbar)^2 + 4\asbar}}{2}.
\end{equation}
Expanding perturbatively in $\asbar$, we obtain
\begin{equation}
\begin{aligned}
\omega(\gamma) &= \frac{\asbar}{\gamma} - \frac{\asbar^2}{\gamma^3} + \frac{2\asbar^3}{\gamma^5} + \cdots \\
&\quad + A_1\left(-\frac{\asbar^2}{\gamma^2} + \frac{3\asbar^3}{\gamma^4} + \cdots\right) + \oo{\NNLL},
\end{aligned}
\end{equation}
which generates the complete all-order LL ($\asbar^n/\gamma^{2n-1}$) and NLL ($A_1\asbar^n/\gamma^{2n-2}$) towers. This agrees with the resummed NLO BFKL result Eq.~\eqref{eq:bfkl-tower}.

Similarly, as $\gamma \to 1$, we obtain
\begin{equation}
\omega = \asbar\,\frac{1 - A_1\omega}{1 - \gamma},
\end{equation}
which, after the same change of conventions, reproduces the fixed-coupling ($\bar b=0$) limit of Eq.~(64b) of Ref.~\cite{Salam:1999cn}.

\begin{figure}[!t]
  \centering
  \includegraphics[width=\columnwidth]{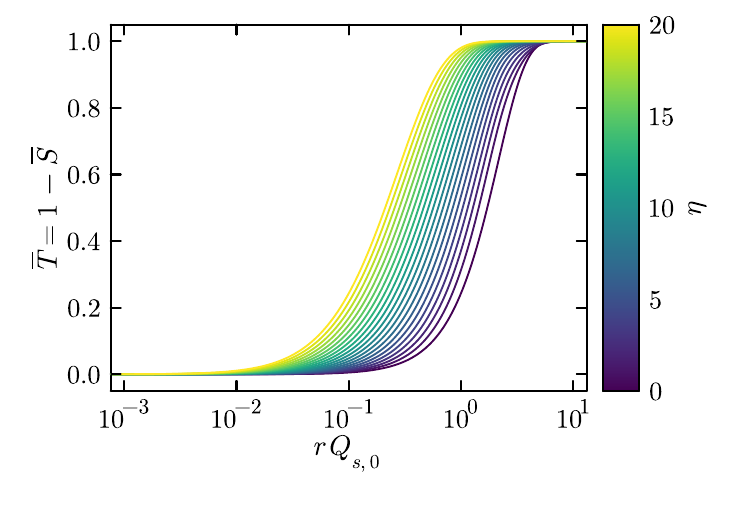}
  \caption{Dipole amplitude $\bar T=1-\Sbar$ as a function of
  $rQ_{s,0}$ for the full resummed NLO BK equation with the
  MV initial condition. The color scale
  indicates the rapidity $0\leq\eta\leq20$. }
  \label{fig:evolution}
\end{figure}

\textit{Numerical results.---} By expressing the transverse integrals in polar coordinates and discretizing the equation on a grid in rapidity $\eta$ and logarithmic dipole size $\xi=\ln(rQ_{s,0})$, we numerically solve the complete resummed NLO BK equation $\pe \Sbar = \mathcal F_{\mathrm{tot}}$ as a delay-differential equation with the parameter based on Ref.~\cite{Lappi:2016fmu}. The two-dimensional integrals and the nested four-dimensional counterterm integrals are evaluated directly, whereas the DTI term is computed via Sobol quasi-Monte Carlo (QMC). Off-grid values are obtained by linear interpolation, with a constant-past condition setting $\Sbar (\eta < 0) = \Sbar (\eta=0)$~\cite{Ducloue:2019ezk,Ducloue:2019jmy}. We have adopted several initial conditions, including the MV~\cite{McLerran:1993ni, Albacete:2009fh}, GBW~\cite{Golec-Biernat:1998zce}, and IIM~\cite{Iancu:2003ge}, and found that the evolution is stable and positive ($0\le \Sbar \le 1$). Further details are given in Appendix~\ref{app:num}.

Fig.~\ref{fig:evolution} shows the evolution of $\bar{T} = 1 - \Sbar$ from
$\eta = 0$ to $20$ for the MV initial condition. We also have extended the evolution to $\eta = 1000$ and found no
sign of instability. The bound $\Sbar \le 1$ ($\bar{T} \ge 0$) is strictly preserved in all runs. For the lower bound $\Sbar \ge 0$ ($\bar{T} \le 1$), $\Sbar$ may take small negative values
($|\Sbar| \lesssim 10^{-7}$) at small $\eta$ in the deep saturation regime when the QMC sampling precision is relatively low. Changing the seed or increasing the number of sampling points reduces or eliminates this negativity, indicating
that it arises from QMC noise rather than the evolution itself. Moreover, this negativity occurs only for the MV and GBW initial conditions. As $\eta$ grows, the negativity vanishes. We therefore conclude that our resummed NLO BK equation
preserves $0 \le \Sbar \le 1$ throughout the evolution. 

\begin{figure}[!tbp] %!t
  \centering
  \includegraphics[width=\columnwidth]{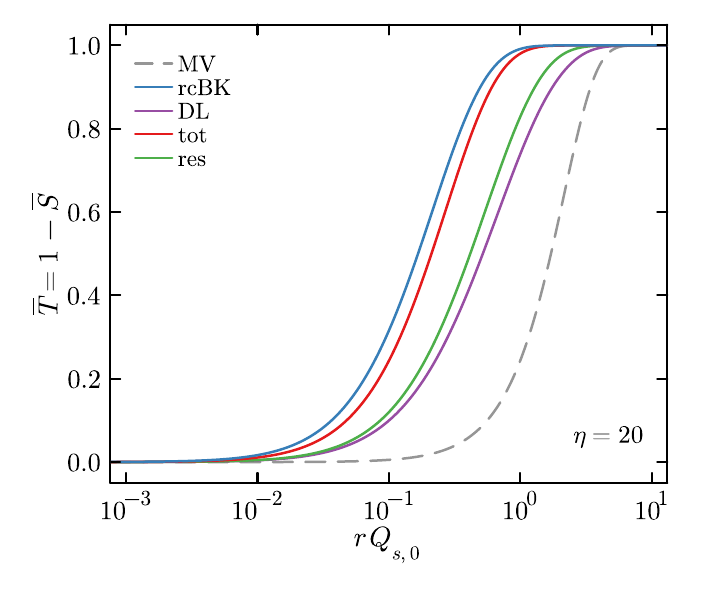}
  \caption{Comparison of $\bar{T} = 1 - \Sbar$ at $\eta = 20$ for the MV initial
  condition. Here rcBK uses the Balitsky running-coupling kernel with neither rapidity shifts nor remainder; tot denotes our complete resummed equation including all remainder terms, $\pe \Sbar = \mathcal F_\mathrm{tot}$; DL sets $c_{ab;r} \equiv 0$ (omitting SL resummation) while also retaining the remainder; res denotes resummation without remainder, $\pe \Sbar = \mathcal F_\mathrm{res}$.}
  \label{fig:comparison}
\end{figure}

Figure~\ref{fig:comparison} compares our full resummed NLO BK evolution (``tot'') with rcBK, DL only, and resummation without the remainder (``res'') at $\eta=20$. The DL curve, which omits the SL resummation, evolves considerably more slowly than the other three. The difference between ``tot'' and ``res'' is visible but small, indicating that the remainder gives a modest but non-negligible correction. Perhaps surprisingly, the full resummed result lies relatively close to rcBK, although the two remain clearly separated. Systematic resummation is therefore essential for a theoretically controlled small-$x$ evolution that can be used reliably in phenomenology.

\textit{Conclusions.---}We resum double and single transverse logarithms in the NLO BK equation by shifting the target rapidity of each daughter dipole. The single logarithm arises from integrating over the intermediate dipole size in the part of the NLO kernel with two transverse integrations. Expanding the daughter shift to NLO reproduces this logarithm with the identical intermediate-dipole $S$-matrix structure, so the cancellation in the matched remainder persists beyond the dilute limit. In the dilute limit, the kernel recovers the LL and NLL collinear towers of BFKL evolution. Numerical solutions are stable across the various initial conditions and respect $0\leq \bar S\leq 1$ within integration uncertainties, with no instability observed up to $\eta=1000$. Combined with NLO impact factors already available, the resummed evolution makes the global analyses and quantitative tests of gluon saturation possible at full NLO accuracy in small-$x$ deep-inelastic scattering and forward particle production in proton-nucleus collisions.

\begin{acknowledgments}
We thank Yoshitaka Hatta, Edmond Iancu, Yuri Kovchegov, Cyrille Marquet, Alfred Mueller, Yu Shi, and Feng Yuan for useful comments. This work is supported in part by the Ministry of Science and Technology of China under Grant No. 2024YFA1611004, by the Natural Science Foundation of China under Grant Nos.~12625506, 12690091, and 12647103, by the Natural Science Foundation of Guangdong Province under Grant No.~2026A1515011242, and by the CUHK-Shenzhen University Development Fund under Grant No. UDF01001859. Many details of this work were assisted by GPT-6 Pro and Claude Opus 5.5.
\end{acknowledgments}

\bibliography{references}

\appendix
\onecolumngrid
\setlength{\abovedisplayskip}{6pt plus 2pt minus 3pt}
\setlength{\belowdisplayskip}{6pt plus 2pt minus 3pt}
\setcounter{secnumdepth}{2}
\section{NLO BK equation in target rapidity $\eta$}
\label{app:matched}
We first assume a translationally invariant target and work in the large-$N_c$ pure-glue ($N_f = 0$) limit with the following convention
\begin{equation}
\asbar \equiv \frac{N_c \alpha_s}{\pi}, \qquad
\bar{b} = \frac{11 N_c - 2 N_f}{12 N_c} = \frac{11}{12}, \qquad
A_1 = \frac{11}{12}.
\end{equation}
In projectile rapidity $Y$, the fixed-order NLO BK equation reads \cite{Balitsky:2007feb, Ducloue:2019ezk}
\begin{align}
\pdv{S_{xy}(Y)}{Y} &= \frac{\asbar}{2\pi} \int \dd^2\vz\,
\frac{(\vx-\vy)^2}{(\vx-\vz)^2(\vz-\vy)^2}
\Biggl\{ 1 + \asbar \Biggl[
\bar{b} \ln\!\big((\vx-\vy)^2\mu^2\big)
- \bar{b} \frac{(\vx-\vz)^2 - (\vy-\vz)^2}{(\vx-\vy)^2}
\ln\frac{(\vx-\vz)^2}{(\vy-\vz)^2}
\notag \\
&\qquad + \frac{67}{36} - \frac{\pi^2}{12}
- \frac{1}{2} \ln\frac{(\vx-\vz)^2}{(\vx-\vy)^2}
\ln\frac{(\vy-\vz)^2}{(\vx-\vy)^2}
\Biggr] \Biggr\}
\big[S_{xz}(Y)S_{zy}(Y) - S_{xy}(Y)\big]
\notag \\
&\quad + \frac{\asbar^2}{8\pi^2} \int \frac{\dd^2\vu\,\dd^2\vz}{(\vu-\vz)^4}
\Biggl\{ -2
+ \frac{(\vx-\vu)^2(\vy-\vz)^2 + (\vx-\vz)^2(\vy-\vu)^2 - 4(\vx-\vy)^2(\vu-\vz)^2}
{(\vx-\vu)^2(\vy-\vz)^2 - (\vx-\vz)^2(\vy-\vu)^2}
\ln\frac{(\vx-\vu)^2(\vy-\vz)^2}{(\vx-\vz)^2(\vy-\vu)^2}
\notag \\
&\qquad + \frac{(\vx-\vy)^2(\vu-\vz)^2}{(\vx-\vu)^2(\vy-\vz)^2}
\Biggl[ 1 + \frac{(\vx-\vy)^2(\vu-\vz)^2}
{(\vx-\vu)^2(\vy-\vz)^2 - (\vx-\vz)^2(\vy-\vu)^2} \Biggr]
\ln\frac{(\vx-\vu)^2(\vy-\vz)^2}{(\vx-\vz)^2(\vy-\vu)^2}
\Biggr\}
\notag \\
&\qquad \times \big[S_{xu}(Y)S_{uz}(Y)S_{zy}(Y) - S_{xu}(Y)S_{uy}(Y)\big].
\label{eq:app-nlo-Y}
\end{align}
Switching to the target rapidity $\eta = Y - \rho$ with $\rho \equiv \ln[1/((\vx-\vy)^2 Q_0^2)]$ and $\Sbar_{xy}(\eta) \equiv S_{xy}(\eta+\rho)$, a daughter dipole carries a shifted rapidity argument~\cite{Ducloue:2019ezk},
\begin{equation}
S_{xz}(Y) = S_{xz}(\eta+\rho)
= S_{xz}\!\left(\eta + \rho_{xz} + \ln\frac{(\vx-\vz)^2}{(\vx-\vy)^2}\right)
= \Sbar_{xz}\!\left(\eta + \ln\frac{(\vx-\vz)^2}{(\vx-\vy)^2}\right),
\end{equation}
where $\rho_{xz} \equiv \ln[1/((\vx-\vz)^2 Q_0^2)]$, and similarly for $S_{zy}(Y)$. Expanding the shift to first order and substituting the LO BK equation for the rapidity derivative gives~\cite{Ducloue:2019ezk}
\begin{align}
\Sbar_{xz}\!\left(\eta + \ln\frac{(\vx-\vz)^2}{(\vx-\vy)^2}\right)
&= \Sbar_{xz}(\eta) + \ln\frac{(\vx-\vz)^2}{(\vx-\vy)^2}\,\pe \Sbar_{xz}(\eta) + \oo{\asbar^2}
\notag \\
&= \Sbar_{xz}(\eta) + \frac{\asbar}{2\pi} \int \dd^2\vu\,
\frac{(\vx-\vz)^2}{(\vx-\vu)^2(\vu-\vz)^2}
\ln\frac{(\vx-\vz)^2}{(\vx-\vy)^2}
\big[\Sbar_{xu}(\eta)\Sbar_{uz}(\eta) - \Sbar_{xz}(\eta)\big] + \oo{\asbar^2}.
\end{align}
Because shifts inside the NLO terms of Eq.~\eqref{eq:app-nlo-Y} enter only at $\oo{\asbar^3}$, the $Y \to \eta$ conversion only generates two additional
$\oo{\asbar^2}$ terms from shifting the two daughter dipoles in the LO part. For a translationally invariant target ($\Sbar_{ab} = \Sbar(\vb{a}-\vb{b})$),
these two contributions are equal under
$(\vu,\vz) \mapsto (\vx + \vy - \vz, \vx + \vy - \vu)$ and combine into a single term. With all dipoles evaluated at $\eta$, the LO term in projectile rapidity becomes
\begin{align}
\eval{\pe \Sbar_{xy}(\eta)}_{\mathrm{LO}}
&= \frac{\asbar}{2\pi} \int \dd^2\vz\,
\frac{(\vx-\vy)^2}{(\vx-\vz)^2(\vz-\vy)^2}
\big[\Sbar_{xz}(\eta)\Sbar_{zy}(\eta) - \Sbar_{xy}(\eta)\big]
\notag \\
&\quad + \frac{\asbar^2}{2\pi^2} \int \dd^2\vu\,\dd^2\vz\,
\frac{(\vx-\vy)^2}{(\vx-\vu)^2(\vu-\vz)^2(\vz-\vy)^2}
\ln\frac{(\vu-\vy)^2}{(\vx-\vy)^2} \notag \\
& \quad \quad \times \big[\Sbar_{xu}(\eta)\Sbar_{uz}(\eta)\Sbar_{zy}(\eta) - \Sbar_{xu}(\eta)\Sbar_{uy}(\eta)\big]
+ \oo{\asbar^3}.
\end{align}

The complete fixed-order NLO BK equation in target rapidity is therefore $\pe \Sbar_{xy}(\eta) = \mathcal{F}_{\FO}^{\NLO} + \oo{\asbar^3}$, with
\begin{align}
\mathcal{F}_{\FO}^{\NLO} &= \frac{\asbar}{2\pi} \int \dd^2\vz\,
\frac{(\vx-\vy)^2}{(\vx-\vz)^2(\vz-\vy)^2}
\Biggl\{ 1 + \asbar \Biggl[
\bar{b} \ln\!\big[(\vx-\vy)^2\mu^2\big]
- \bar{b} \frac{(\vx-\vz)^2 - (\vy-\vz)^2}{(\vx-\vy)^2}
\ln\frac{(\vx-\vz)^2}{(\vy-\vz)^2}
\notag \\
&\qquad + \frac{67}{36} - \frac{\pi^2}{12}
- \frac{1}{2} \ln\frac{(\vx-\vz)^2}{(\vx-\vy)^2}
\ln\frac{(\vy-\vz)^2}{(\vx-\vy)^2}
\Biggr] \Biggr\}
\big[\Sbar_{xz}(\eta)\Sbar_{zy}(\eta) - \Sbar_{xy}(\eta)\big]
\notag \\
&\quad + \frac{\asbar^2}{8\pi^2} \int \frac{\dd^2\vu\,\dd^2\vz}{(\vu-\vz)^4}
\Biggl\{ -2
+ \frac{(\vx-\vu)^2(\vy-\vz)^2 + (\vx-\vz)^2(\vy-\vu)^2 - 4(\vx-\vy)^2(\vu-\vz)^2}
{(\vx-\vu)^2(\vy-\vz)^2 - (\vx-\vz)^2(\vy-\vu)^2}
\ln\frac{(\vx-\vu)^2(\vy-\vz)^2}{(\vx-\vz)^2(\vy-\vu)^2}
\notag \\
&\qquad + \frac{(\vx-\vy)^2(\vu-\vz)^2}{(\vx-\vu)^2(\vy-\vz)^2}
\Biggl[ 1 + \frac{(\vx-\vy)^2(\vu-\vz)^2}
{(\vx-\vu)^2(\vy-\vz)^2 - (\vx-\vz)^2(\vy-\vu)^2} \Biggr]
\ln\frac{(\vx-\vu)^2(\vy-\vz)^2}{(\vx-\vz)^2(\vy-\vu)^2}
\Biggr\}
\notag \\
&\qquad \times \big[\Sbar_{xu}(\eta)\Sbar_{uz}(\eta)\Sbar_{zy}(\eta) - \Sbar_{xu}(\eta)\Sbar_{uy}(\eta)\big]
\notag \\
&\quad + \frac{\asbar^2}{2\pi^2} \int \dd^2\vu\,\dd^2\vz\,
\frac{(\vx-\vy)^2}{(\vx-\vu)^2(\vu-\vz)^2(\vz-\vy)^2}
\ln\frac{(\vu-\vy)^2}{(\vx-\vy)^2}
\big[\Sbar_{xu}(\eta)\Sbar_{uz}(\eta)\Sbar_{zy}(\eta) - \Sbar_{xu}(\eta)\Sbar_{uy}(\eta)\big].
\label{eq:app-F-FO}
\end{align}

\section{Resummed NLO BK}
\label{app:res}
The resummed part $\mathcal{F}_{\res} $ is defined as
\begin{equation}
\mathcal{F}_{\res} \equiv \int \dd^2\vz\, K_{\mathrm{rc}}^{\mathrm{Bal}}(\vx,\vy,\vz)
\big[\Sbar_{xz}(\eta-\Delta_{xz;r})\Sbar_{zy}(\eta-\Delta_{zy;r}) - \Sbar_{xy}(\eta)\big],
\label{eq:app-F-res}
\end{equation}
where $r \equiv |\vx-\vy|$ and the rapidity shift
\begin{equation}
\Delta_{ab;r} \equiv \delta_{ab;r} + c_{ab;r}
\end{equation}
consists of the double-logarithmic and single-logarithmic shifts,
\begin{align}
\delta_{ab;r} &= \max\!\left\{0, \ln\frac{(\vx-\vy)^2}{(\vb{a}-\vb{b})^2}\right\},
\label{eq:app-delta} \\
c_{ab;r} &= A_1\left[1 - \min\!\left\{
\frac{(\vb{a}-\vb{b})^2}{(\vx-\vy)^2},
\frac{(\vx-\vy)^2}{(\vb{a}-\vb{b})^2}
\right\}\right].
\label{eq:app-c}
\end{align}
The Balitsky running-coupling kernel~\cite{Balitsky:2006wa} is given by
\begin{equation}
K_{\mathrm{rc}}^{\mathrm{Bal}}(\vx,\vy,\vz)
= \frac{\asbar(r^2)}{2\pi}
\left[
\frac{(\vx-\vy)^2}{(\vx-\vz)^2(\vz-\vy)^2}
+ \frac{1}{(\vx-\vz)^2}
\left(\frac{\asbar((\vx-\vz)^2)}{\asbar((\vz-\vy)^2)} - 1\right) + \frac{1}{(\vz-\vy)^2}
\left(\frac{\asbar((\vz-\vy)^2)}{\asbar((\vx-\vz)^2)} - 1\right)
\right],
\label{eq:app-Kbal}
\end{equation}
with $\asbar(r^2) \equiv \frac{N_c}{\pi}\alpha_s(\mu^2 \sim 1/r^2)$. 

To extract $\mathcal{F}_{\res}^{\NLO}$, we expand both the running coupling and the delayed daughter amplitudes through $\oo{\asbar^2}$. The one-loop running coupling gives
\begin{align}
\asbar((\vx-\vy)^2) &= \asbar + \bar{b}\asbar^2 \ln\!\big[(\vx-\vy)^2\mu^2\big] + \oo{\asbar^3}, \\
\frac{\asbar((\vx-\vz)^2)}{\asbar((\vz-\vy)^2)} &= 1 + \bar{b}\asbar \ln\frac{(\vx-\vz)^2}{(\vz-\vy)^2} + \oo{\asbar^2},
\end{align}
For the shifted daughter dipoles, $\Delta_{ab;r} = \delta_{ab;r} + c_{ab;r}$ carries no power of $\asbar$, while $\pe \Sbar \sim \oo{\asbar}$, thus the resulting formal expansion of the real term is
\begin{equation}
\Sbar_{xz}(\eta-\Delta_{xz;r})\Sbar_{zy}(\eta-\Delta_{zy;r})
= \Sbar_{xz}(\eta)\Sbar_{zy}(\eta)
- \Delta_{xz;r}\Sbar_{zy}(\eta)\pe\Sbar_{xz}(\eta) - \Delta_{zy;r}\Sbar_{xz}(\eta)\pe\Sbar_{zy}(\eta) + \oo{\asbar^2}.
\end{equation}

In the derivative terms, only the LO part of $K_{\mathrm{rc}}^{\mathrm{Bal}}$ and the LO BK expression for $\pe \Sbar$ are needed through $\oo{\asbar^2}$. Combining the two symmetric daughter terms yields $\mathcal{F}_{\res} = \mathcal{F}_{\res}^{\NLO} + \oo{\asbar^3}$, with
\begin{align}
\mathcal{F}_{\res}^{\NLO} &= \frac{\asbar}{2\pi} \int \dd^2\vz\,
\frac{(\vx-\vy)^2}{(\vx-\vz)^2(\vz-\vy)^2}
\big[\Sbar_{xz}(\eta)\Sbar_{zy}(\eta) - \Sbar_{xy}(\eta)\big]
\notag \\
&\quad + \frac{\asbar^2}{2\pi} \int \dd^2\vz\,
\frac{(\vx-\vy)^2}{(\vx-\vz)^2(\vz-\vy)^2}
\Biggl[
\bar{b}\ln\!\big[(\vx-\vy)^2\mu^2\big]
- \bar{b}\frac{(\vx-\vz)^2 - (\vz-\vy)^2}{(\vx-\vy)^2}
\ln\frac{(\vx-\vz)^2}{(\vz-\vy)^2}
\Biggr]
\big[\Sbar_{xz}(\eta)\Sbar_{zy}(\eta) - \Sbar_{xy}(\eta)\big]
\notag \\
&\quad - \frac{\asbar^2}{2\pi^2} \int \dd^2\vu\,\dd^2\vz\,
\frac{(\vx-\vy)^2\,\Delta_{uy;r}}{(\vx-\vu)^2(\vu-\vz)^2(\vz-\vy)^2}
\big[\Sbar_{xu}(\eta)\Sbar_{uz}(\eta)\Sbar_{zy}(\eta) - \Sbar_{xu}(\eta)\Sbar_{uy}(\eta)\big]
\label{eq:app-F-res-NLO}
\end{align}
Note that the NLO running-coupling terms in Eq.~\eqref{eq:app-F-res-NLO} match those in Eq.~\eqref{eq:app-F-FO} identically and therefore cancel out of the matched remainder $\mathcal{F}_{\FO}^{\NLO} - \mathcal{F}_{\res}^{\NLO}$. 

Substituting Eqs.~\eqref{eq:app-F-FO} and \eqref{eq:app-F-res-NLO} into $\pe \Sbar_{xy}(\eta) = \mathcal{F}_{\mathrm{tot}} \equiv \mathcal{F}_{\res} + [\mathcal{F}_{\FO}^{\NLO} - \mathcal{F}_{\res}^{\NLO}]$ gives the complete matched evolution equation,
\begin{align}
\pe \Sbar_{xy}(\eta) &= \int \dd^2\vz\, K_{\mathrm{rc}}^{\mathrm{Bal}}(\vx,\vy,\vz)
\big[\Sbar_{xz}(\eta-\delta_{xz;r}-c_{xz;r})\Sbar_{zy}(\eta-\delta_{zy;r}-c_{zy;r}) - \Sbar_{xy}(\eta)\big]
\notag \\
&\quad + \frac{\asbar^2}{2\pi} \int \dd^2\vz\,
\frac{(\vx-\vy)^2}{(\vx-\vz)^2(\vz-\vy)^2}
\Biggl[ \frac{67}{36} - \frac{\pi^2}{12}
- \frac{1}{2} \ln\frac{(\vx-\vz)^2}{(\vx-\vy)^2}
\ln\frac{(\vy-\vz)^2}{(\vx-\vy)^2} \Biggr]
\big[\Sbar_{xz}(\eta)\Sbar_{zy}(\eta) - \Sbar_{xy}(\eta)\big]
\notag \\
&\quad + \frac{\asbar^2}{8\pi^2} \int \frac{\dd^2\vu\,\dd^2\vz}{(\vu-\vz)^4}
\Biggl\{ -2
+ \frac{(\vx-\vu)^2(\vy-\vz)^2 + (\vx-\vz)^2(\vy-\vu)^2 - 4(\vx-\vy)^2(\vu-\vz)^2}
{(\vx-\vu)^2(\vy-\vz)^2 - (\vx-\vz)^2(\vy-\vu)^2}
\ln\frac{(\vx-\vu)^2(\vy-\vz)^2}{(\vx-\vz)^2(\vy-\vu)^2}
\notag \\
&\qquad+ \frac{(\vx-\vy)^2(\vu-\vz)^2}{(\vx-\vu)^2(\vy-\vz)^2}
\Biggl[ 1 + \frac{(\vx-\vy)^2(\vu-\vz)^2}
{(\vx-\vu)^2(\vy-\vz)^2 - (\vx-\vz)^2(\vy-\vu)^2} \Biggr]
\ln\frac{(\vx-\vu)^2(\vy-\vz)^2}{(\vx-\vz)^2(\vy-\vu)^2}
\Biggr\}
\notag \\
&\qquad \times \big[\Sbar_{xu}(\eta)\Sbar_{uz}(\eta)\Sbar_{zy}(\eta) - \Sbar_{xu}(\eta)\Sbar_{uy}(\eta)\big]
\notag \\
&\quad + \frac{\asbar^2}{2\pi^2} \int \dd^2\vu\,\dd^2\vz\,
\frac{(\vx-\vy)^2}{(\vx-\vu)^2(\vu-\vz)^2(\vz-\vy)^2}
\Biggl[\ln\frac{(\vu-\vy)^2}{(\vx-\vy)^2} + \delta_{uy;r} + c_{uy;r}\Biggr]
\notag \\
&\qquad \times \big[\Sbar_{xu}(\eta)\Sbar_{uz}(\eta)\Sbar_{zy}(\eta) - \Sbar_{xu}(\eta)\Sbar_{uy}(\eta)\big].
\label{eq:app-F-tot}
\end{align}
Eq.~\eqref{eq:app-F-tot}, formulated in target rapidity, can be viewed as a resummation improved version of the fixed-order NLO BK equation in projectile rapidity, Eq.~\eqref{eq:app-nlo-Y}. After the resummation improvement, it is free of the instabilities of the fixed-order equation and is ready for numerical studies.
The first term replaces the LO BK term with the resummed operator $\mathcal{F}_{\res}$. The second and third terms are the remaining fixed-order NLO contributions. The second term contains an explicit product of two logarithms and is the source of the double-logarithmic (DL) singularity. The third term generates the single-logarithmic (SL) singularity corresponding to the DGLAP $g \to gg$ splitting involving two transverse integrals. Hence, it is also referred to as the double-transverse-integral (DTI) term. The final term combines the $\ln[(\vu-\vy)^2/(\vx-\vy)^2]$ piece induced by the $Y \to \eta$ rapidity conversion with the $\delta$ and $c$ counterterms obtained by expanding $\mathcal{F}_{\res}$ to $\oo{\asbar^2}$. Together, the $Y \to \eta$ logarithm and $\delta_{uy;r}$ cancel the DL singularity as in Ref.~\cite{Ducloue:2019ezk}, whereas $c_{uy;r}$ cancels the SL singularity of the DTI term, which is the new ingredient of this work. Although the last three terms appear lengthy, they simply form the matched remainder
$\mathcal{F}_{\FO}^{\NLO} - \mathcal{F}_{\res}^{\NLO}$ and contain no singularities, as we verify explicitly in Appendix~\ref{app:mellin}. 

A further requirement comes from the mixing of double and single logarithms at higher orders. Let $L$ denote a transverse logarithm. The LL series
\begin{equation}
        \asbar^n L^{2n} =(\asbar L^2)^n 
\end{equation}
is generated by double logarithms alone, so DL resummation can be formulated on its own.  At NLO ($n=1$), the NLL term is purely single-logarithmic, $\asbar L$. One may ask whether single logarithms can likewise be resummed separately. For $n \ge 1$, the NLL series is a mixed tower
\begin{equation}
        \asbar^n L^{2n-1} = (\asbar L) (\asbar L^2)^{n-1},
\end{equation}
with one single logarithm and $n-1$ double logarithms. Since $n=1$ is the only order at which double logarithms do not enter the NLL term, resumming single logarithms alone does not capture the NLL structure to all orders. 

This mixing follows from splitting $\Delta= \delta+c$, with $\delta \sim L$ and $c \sim 1$. The transverse integration over the BK kernel supplies one logarithm, so $\pe \sim \asbar L$, giving $\delta \pe \sim \asbar L^2$ (DL) and $c \pe \sim \asbar L$ (SL),
\begin{equation}
        e^{-\Delta \pe} = e^{-\delta \pe} e^{-c \pe} = e^{-\delta \pe} (1-c \pe)+\oo{\NNLL}.
\end{equation}

\section{Cancellation of NLO poles in Mellin space}
\label{app:mellin}

\subsection{Transverse Mellin dictionary}

Let $t \equiv (\vb{a}-\vb{b})^2/r^2$ denote the squared ratio of a daughter-dipole size to the parent-dipole size $r \equiv |\vx-\vy|$. The collinear limit $t \ll 1$ maps to $\gamma \to 0$, while the anti-collinear limit $t \gg 1$ maps to $\gamma \to 1$. On the collinear side,
\begin{equation}
\int_0^1 \dd t\, t^{\gamma-1} = \frac{1}{\gamma}, \qquad
\int_0^1 \dd t\, t^{\gamma-1}\ln\frac{1}{t} = \frac{1}{\gamma^2}, \qquad
\int_0^1 \dd t\, t^{\gamma-1}\ln^2\frac{1}{t} = \frac{2}{\gamma^3}.
\end{equation}
Combining the $c$-shift weight with the azimuthally averaged LO BK kernel and factoring out $A_1$, we obtain the radial weight
\begin{equation}
f(t) \equiv \frac{1 - \min(t,t^{-1})}{|1-t|} =
\begin{cases}
1, & 0 < t < 1, \\
t^{-1}, & t > 1.
\end{cases}
\end{equation}
Defining $\mathcal{M}[g](\gamma) \equiv \int_0^\infty \dd t\, t^{\gamma-1} g(t)$ and $L(t) \equiv |\ln t|$, one obtains the corresponding transforms for $0 < \Re\gamma < 1$,
\begin{align}
\mathcal{M}[f](\gamma) &= \frac{1}{\gamma} + \frac{1}{1-\gamma}, \label{eq:app-Mf} \\
\mathcal{M}[fL](\gamma) &= \frac{1}{\gamma^2} + \frac{1}{(1-\gamma)^2}, \\
\mathcal{M}[fL^2](\gamma) &= \frac{2}{\gamma^3} + \frac{2}{(1-\gamma)^3}.
\end{align}
Therefore, a constant weight relative to $f(t)$ gives a simple pole at both endpoints ($\gamma \to 0$ and $\gamma \to 1$). One and two additional powers of $L$ give double and triple poles, respectively.

\subsection{Remainder in Mellin space}

We now evaluate the remainder $\mathcal{F}_{\FO}^{\NLO} - \mathcal{F}_{\res}^{\NLO}$ in Eq.~\eqref{eq:app-F-tot} in Mellin space. Linearizing via $\Sbar_{ab} = 1 - \bar{T}_{ab}$ gives
\begin{align}
\Sbar_{xz}\Sbar_{zy} - \Sbar_{xy} &= -\big(\bar{T}_{xz} + \bar{T}_{zy} - \bar{T}_{xy}\big) + \oo{\bar{T}^2}, \\
\Sbar_{xu}\big(\Sbar_{uz}\Sbar_{zy} - \Sbar_{uy}\big) &= -\big(\bar{T}_{uz} + \bar{T}_{zy} - \bar{T}_{uy}\big) + \oo{\bar{T}^2}.
\end{align}
Inserting the Mellin mode $\bar{T}_{ab}(\eta) = e^{\omega\eta}[(\vb{a}-\vb{b})^2 Q_0^2]^\gamma$ ($0 < \Re\gamma < 1$), we define the contribution $\omega_X(\gamma)$ of each remainder term $X$ through $\eval{\pe \bar{T}_{xy}}_X \equiv \omega_X(\gamma)\bar{T}_{xy}$. Below, $\chi_0(\gamma) = 2\psi(1) - \psi(\gamma) - \psi(1-\gamma)$ denotes the LO BFKL eigenvalue. As established by the Mellin dictionary above, double and triple poles at $\gamma \to 0$ or $\gamma \to 1$ correspond directly to single and double transverse logarithms, respectively. Hence, once all contributions $\omega_X(\gamma)$ are summed, the cancellation of all triple and double poles confirms that no logarithmically enhanced terms remain in the linearized remainder. The remaining terms are evaluated below.

\subsubsection{DL term}
\begin{align}
\eval{\pe \Sbar_{xy}}_{\mathrm{DL}} &= -\frac{\asbar^2}{4\pi} \int \dd^2\vz\, \frac{r^2}{(\vx-\vz)^2(\vz-\vy)^2} \ln\frac{(\vx-\vz)^2}{r^2} \ln\frac{(\vz-\vy)^2}{r^2} \big(\Sbar_{xz}\Sbar_{zy} - \Sbar_{xy}\big), \\
\eval{\pe \bar{T}_{xy}}_{\mathrm{DL}} &= -\frac{\asbar^2}{4\pi} \int \dd^2\vz\, \frac{r^2}{(\vx-\vz)^2(\vz-\vy)^2} \ln\frac{(\vx-\vz)^2}{r^2} \ln\frac{(\vz-\vy)^2}{r^2} \big(\bar{T}_{xz} + \bar{T}_{zy} - \bar{T}_{xy}\big), \\
\omega_{\mathrm{DL}}(\gamma) &= -\frac{\asbar^2}{4\pi r^{2\gamma}} \int \dd^2\vz\, \frac{r^2}{(\vx-\vz)^2(\vz-\vy)^2} \ln\frac{(\vx-\vz)^2}{r^2} \ln\frac{(\vz-\vy)^2}{r^2} \big[(\vx-\vz)^{2\gamma} + (\vz-\vy)^{2\gamma} - r^{2\gamma}\big] \notag \\
&= \frac{\asbar^2}{4} \big[4\zeta(3) - 2\chi_0(\gamma)\chi_0'(\gamma) - \chi_0''(\gamma)\big].
\end{align}
In deriving the above results, one needs to use the standard two-dimensional beta function integral. Let us set $\vb w=(\vz-\vx)/r$, $\vb e=(\vy-\vx)/r$ and use the two-dimensional integral
\begin{equation}
J(a,b)=\int\frac{\dd^2\vb w}{\pi}\,|\vb w|^{2a-2}|\vb w-\vb e|^{2b-2}
=\frac{\Gamma(a)\Gamma(b)\Gamma(1-a-b)}
{\Gamma(1-a)\Gamma(1-b)\Gamma(a+b)}.
\label{eq:J}
\end{equation}
The integral converges for $\Re a,\Re b>0$ and $\Re(a+b)<1$.
Taking the mixed derivative inserts both logarithms. For fixed $a$,
$J(a,b)=1/b+\chi_0(a)+b[\chi_0^2(a)+\chi_0'(a)]/2+\mathcal O(b^2)$.
Thus $J_{ab}(\gamma,0)=\chi_0\chi_0'+\chi_0''/2$ and
$J_{ab}(0,0)=4\zeta(3)$, where $J_{ab}=\partial_a\partial_b J$
is evaluated by continuity after differentiation.
The real and virtual terms give
$-\asbar^2[2J_{ab}(\gamma,0)-J_{ab}(0,0)]/4$.

\subsubsection{$Y \to \eta$ term}
\begin{align}
\eval{\pe \Sbar_{xy}}_{Y\to\eta} &= \frac{\asbar^2}{2\pi^2} \int \dd^2\vu\,\dd^2\vz\, \frac{r^2}{(\vx-\vu)^2(\vu-\vz)^2(\vz-\vy)^2} \ln\frac{(\vu-\vy)^2}{r^2}\,\Sbar_{xu}\big(\Sbar_{uz}\Sbar_{zy} - \Sbar_{uy}\big), \\
\eval{\pe \bar{T}_{xy}}_{Y\to\eta} &= \frac{\asbar^2}{2\pi^2} \int \dd^2\vu\,\dd^2\vz\, \frac{r^2 \ln\qty[(\vu-\vy)^2/r^2]}{(\vx-\vu)^2(\vu-\vz)^2(\vz-\vy)^2} \big(\bar{T}_{uz} + \bar{T}_{zy} - \bar{T}_{uy}\big), \\
\omega_{Y\to\eta}(\gamma) &= \frac{\asbar^2 \chi_0(\gamma)}{\pi r^{2\gamma}} \int \dd^2\vu\, \frac{r^2 (\vu-\vy)^{2\gamma}}{(\vx-\vu)^2(\vu-\vy)^2} \ln\frac{(\vu-\vy)^2}{r^2} = \asbar^2 \chi_0(\gamma)\chi_0'(\gamma).
\end{align}
Here the inner integral is the LO eigenvalue acting on the
intermediate dipole. Differentiating the outer LO integral with
respect to $\gamma$ inserts the conversion logarithm. 

\subsubsection{$\delta$ counterterm}
\begin{align}
\eval{\pe \Sbar_{xy}}_{\delta} &= \frac{\asbar^2}{2\pi^2} \int \dd^2\vu\,\dd^2\vz\, \frac{r^2\,\delta_{uy;r}}{(\vx-\vu)^2(\vu-\vz)^2(\vz-\vy)^2}\,\Sbar_{xu}\big(\Sbar_{uz}\Sbar_{zy} - \Sbar_{uy}\big), \\
\eval{\pe \bar{T}_{xy}}_{\delta} &= \frac{\asbar^2}{2\pi^2} \int \dd^2\vu\,\dd^2\vz\, \frac{r^2\,\delta_{uy;r}}{(\vx-\vu)^2(\vu-\vz)^2(\vz-\vy)^2} \big(\bar{T}_{uz} + \bar{T}_{zy} - \bar{T}_{uy}\big), \\
\omega_{\delta}(\gamma) &= \frac{\asbar^2 \chi_0(\gamma)}{\pi r^{2\gamma}} \int \dd^2\vu\, \frac{r^2 (\vu-\vy)^{2\gamma}}{(\vx-\vu)^2(\vu-\vy)^2}\,\delta_{uy;r} = \asbar^2 \chi_0(\gamma) \int_0^1 \dd t\,\frac{t^{\gamma-1}}{1-t}\ln\frac{1}{t} = \asbar^2 \chi_0(\gamma)\psi'(\gamma).
\end{align}

\subsubsection{Double-logarithmic cancellation}
Expanding $\omega_{\mathrm{DL}}$, $\omega_{Y\to\eta}$, and $\omega_\delta$ around $\gamma \to 0$ and $\gamma \to 1$ gives
\begin{align}
\omega_{\mathrm{DL}}(\gamma) &= \asbar^2
\begin{cases}
-\zeta(3) + \oo{\gamma^2}, & \gamma \to 0, \\
-\dfrac{1}{(1-\gamma)^3} + \zeta(3) + \oo{(1-\gamma)^2}, & \gamma \to 1,
\end{cases}
\\
\omega_{Y\to\eta}(\gamma) &= \asbar^2
\begin{cases}
-\dfrac{1}{\gamma^3} + 2\zeta(3) + \oo{\gamma^2}, & \gamma \to 0, \\
+\dfrac{1}{(1-\gamma)^3} - 2\zeta(3) + \oo{(1-\gamma)^2}, & \gamma \to 1,
\end{cases}
\\
\omega_{\delta}(\gamma) &= \asbar^2
\begin{cases}
\dfrac{1}{\gamma^3} + \dfrac{\zeta(2)}{\gamma} + 3\zeta(4)\gamma + \oo{\gamma^2}, & \gamma \to 0, \\
\dfrac{\zeta(2)}{1-\gamma} + 2\zeta(3) + 3\zeta(4)(1-\gamma) + \oo{(1-\gamma)^2}, & \gamma \to 1.
\end{cases}
\end{align}
Thus the triple poles cancel identically at both endpoints~\cite{Ducloue:2019ezk}:
\begin{equation*}
\begin{array}{c|cc}
& \gamma \to 0 & \gamma \to 1 \\ \hline
\mathrm{DL} & 0 & -\dfrac{\asbar^2}{(1-\gamma)^3} \\[8pt]
Y \to \eta & -\dfrac{\asbar^2}{\gamma^3} & +\dfrac{\asbar^2}{(1-\gamma)^3} \\[8pt]
\delta & +\dfrac{\asbar^2}{\gamma^3} & 0
\end{array}
\end{equation*}

\subsubsection{Double-transverse-integral (DTI) term}
\begin{align}
\eval{\pe \Sbar_{xy}}_{\text{DTI}} &= \frac{\asbar^2}{8\pi^2} \int \frac{\dd^2\vu\,\dd^2\vz}{(\vu-\vz)^4} \Biggl\{ -2 + \frac{(\vx-\vu)^2(\vy-\vz)^2 + (\vx-\vz)^2(\vy-\vu)^2 - 4r^2(\vu-\vz)^2}{(\vx-\vu)^2(\vy-\vz)^2 - (\vx-\vz)^2(\vy-\vu)^2} \ln\frac{(\vx-\vu)^2(\vy-\vz)^2}{(\vx-\vz)^2(\vy-\vu)^2} \notag \\
&\qquad + \frac{r^2(\vu-\vz)^2}{(\vx-\vu)^2(\vy-\vz)^2} \Biggl[ 1 + \frac{r^2(\vu-\vz)^2}{(\vx-\vu)^2(\vy-\vz)^2 - (\vx-\vz)^2(\vy-\vu)^2} \Biggr] \ln\frac{(\vx-\vu)^2(\vy-\vz)^2}{(\vx-\vz)^2(\vy-\vu)^2} \Biggr\} \notag \\
&\qquad \times \big(\Sbar_{xu}\Sbar_{uz}\Sbar_{zy} - \Sbar_{xu}\Sbar_{uy}\big),
\\
\eval{\pe \bar{T}_{xy}}_{\text{DTI}} &= \frac{\asbar^2}{8\pi^2} \int \frac{\dd^2\vu\,\dd^2\vz}{(\vu-\vz)^4} \Biggl\{ -2 + \frac{(\vx-\vu)^2(\vy-\vz)^2 + (\vx-\vz)^2(\vy-\vu)^2 - 4r^2(\vu-\vz)^2}{(\vx-\vu)^2(\vy-\vz)^2 - (\vx-\vz)^2(\vy-\vu)^2} \ln\frac{(\vx-\vu)^2(\vy-\vz)^2}{(\vx-\vz)^2(\vy-\vu)^2} \notag \\
&\qquad + \frac{r^2(\vu-\vz)^2}{(\vx-\vu)^2(\vy-\vz)^2} \Biggl[ 1 + \frac{r^2(\vu-\vz)^2}{(\vx-\vu)^2(\vy-\vz)^2 - (\vx-\vz)^2(\vy-\vu)^2} \Biggr] \ln\frac{(\vx-\vu)^2(\vy-\vz)^2}{(\vx-\vz)^2(\vy-\vu)^2} \Biggr\} \notag \\
&\qquad \times \big(\bar{T}_{uz} + \bar{T}_{zy} - \bar{T}_{uy}\big).
\end{align}
As derived in Appendix~\ref{app:gg},
\begin{align}
\frac{\omega_{\text{DTI}}(\gamma)}{\asbar^2} &= \frac{\zeta(3)}{2} - \frac{\pi^2 \cos(\pi\gamma)}{4(1-2\gamma)\sin^2(\pi\gamma)} \left[3 + \frac{2 + 3\gamma(1-\gamma)}{(3-2\gamma)(1+2\gamma)}\right] + \frac{1}{2} \int_0^1 \frac{\dd\xi}{1+\xi} \big(\xi^{\gamma-1} + \xi^{-\gamma}\big) \left[\frac{\pi^2}{6} + 2\operatorname{Li}_2(\xi)\right],
\\[4pt]
\omega_{\text{DTI}}(\gamma) &= \asbar^2
\begin{cases}
-\dfrac{A_1}{\gamma^2} + \left(\dfrac{\pi^2}{12} - \dfrac{67}{36}\right)\dfrac{1}{\gamma} + \oo{1}, & \gamma \to 0, \\[10pt]
-\dfrac{A_1}{(1-\gamma)^2} + \left(\dfrac{\pi^2}{12} - \dfrac{67}{36}\right)\dfrac{1}{1-\gamma} + \oo{1}, & \gamma \to 1,
\end{cases}
\end{align}
with $A_1 = 11/12$.  Note that the simple poles here cancel exactly against those
of the constant term $\frac{67}{36} - \frac{\pi^2}{12}$ in
Eq.~\eqref{eq:app-F-tot}.

\subsubsection{$c$ counterterm}
\begin{align}
\eval{\pe \Sbar_{xy}}_{c} &= \frac{\asbar^2}{2\pi^2} \int \dd^2\vu\,\dd^2\vz\, \frac{r^2\,c_{uy;r}}{(\vx-\vu)^2(\vu-\vz)^2(\vz-\vy)^2}\,\Sbar_{xu}\big(\Sbar_{uz}\Sbar_{zy} - \Sbar_{uy}\big), \\
\eval{\pe \bar{T}_{xy}}_{c} &= \frac{\asbar^2}{2\pi^2} \int \dd^2\vu\,\dd^2\vz\, \frac{r^2\,c_{uy;r}}{(\vx-\vu)^2(\vu-\vz)^2(\vz-\vy)^2} \big(\bar{T}_{uz} + \bar{T}_{zy} - \bar{T}_{uy}\big), \\
\omega_{c}(\gamma) &= \frac{\asbar^2 \chi_0(\gamma)}{\pi r^{2\gamma}} \int \dd^2\vu\, \frac{r^2 (\vu-\vy)^{2\gamma}}{(\vx-\vu)^2(\vu-\vy)^2}\,c_{uy;r} \notag \\
&= \asbar^2 A_1 \chi_0(\gamma) \int_0^\infty \dd t\, t^{\gamma-1}\frac{1-\min(t,t^{-1})}{|1-t|} 
= \asbar^2 A_1 \chi_0(\gamma)\left(\frac{1}{\gamma} + \frac{1}{1-\gamma}\right).
\end{align}
Its endpoint expansions are
\begin{equation}
\omega_c(\gamma) = \asbar^2 A_1
\begin{cases}
\dfrac{1}{\gamma^2} + \dfrac{1}{\gamma} + 1 + [1+2\zeta(3)]\gamma + \oo{\gamma^2}, & \gamma \to 0, \\[6pt]
\dfrac{1}{(1-\gamma)^2} + \dfrac{1}{1-\gamma} + 1 + [1+2\zeta(3)](1-\gamma) + \oo{(1-\gamma)^2}, & \gamma \to 1.
\end{cases}
\end{equation}

\subsubsection{Single-logarithmic cancellation}
The double poles then cancel at both endpoints as shown below.
\begin{equation*}
\begin{array}{c|cc}
& \gamma \to 0 & \gamma \to 1 \\ \hline
\text{DTI} & -\dfrac{A_1\asbar^2}{\gamma^2} & -\dfrac{A_1\asbar^2}{(1-\gamma)^2} \\[8pt]
c & +\dfrac{A_1\asbar^2}{\gamma^2} & +\dfrac{A_1\asbar^2}{(1-\gamma)^2} 
\end{array}
\end{equation*}

\section{Mellin transform of the double-transverse-integral (DTI) term}
\label{app:gg}

Linearizing the DTI term in Eq.~\eqref{eq:app-F-tot} and inserting the Mellin mode $\bar{T}_{ab}(\eta) = e^{\omega\eta}[(\vb{a}-\vb{b})^2 Q_0^2]^\gamma$ gives
\begin{align}
\frac{\omega_{\text{DTI}}(\gamma)}{\asbar^2}
&= \frac{1}{8\pi^2} \int \frac{\dd^2\vu\,\dd^2\vz}{(\vu-\vz)^4}
\Biggl\{ -2
+ \frac{(\vx-\vu)^2(\vy-\vz)^2 + (\vx-\vz)^2(\vy-\vu)^2 - 4r^2(\vu-\vz)^2}
{(\vx-\vu)^2(\vy-\vz)^2 - (\vx-\vz)^2(\vy-\vu)^2}
\ln\frac{(\vx-\vu)^2(\vy-\vz)^2}{(\vx-\vz)^2(\vy-\vu)^2}
\notag \\
&\quad + \frac{r^2(\vu-\vz)^2}{(\vx-\vu)^2(\vy-\vz)^2}
\Biggl[ 1 + \frac{r^2(\vu-\vz)^2}
{(\vx-\vu)^2(\vy-\vz)^2 - (\vx-\vz)^2(\vy-\vu)^2} \Biggr]
\ln\frac{(\vx-\vu)^2(\vy-\vz)^2}{(\vx-\vz)^2(\vy-\vu)^2}
\Biggr\}
\notag \\
&\quad \times \Biggl[
\left(\frac{(\vu-\vz)^2}{r^2}\right)^\gamma
+ \left(\frac{(\vz-\vy)^2}{r^2}\right)^\gamma
- \left(\frac{(\vu-\vy)^2}{r^2}\right)^\gamma
\Biggr].
\label{eq:app-gg-direct}
\end{align}
Setting $\vy = \vb{0}$, $\vx = \vb{r}$, and $\vu = \vb{z}'$, one transverse integration can be performed explicitly following Ref.~\cite[Eqs.~(112), (113), (120), (123), and (124)]{Balitsky:2010jf}, yielding
\begin{equation}
\frac{\omega_{\text{DTI}}(\gamma)}{\asbar^2}
= \frac{\zeta(3)}{2} + \frac{1}{4\pi} \int \dd^2\vb{z}'
\left(\frac{z'^2}{r^2}\right)^{\gamma-1}
\big[F(\vb{r},\vb{z}') + \Phi(\vb{r},\vb{z}')\big],
\label{eq:app-gg-onefold}
\end{equation}
where the coordinate-space kernels are
\begin{align}
F(\vb{r},\vb{z}') &= \frac{3(\vb{r}\cdot\vb{z}')^2 - 2r^2 z'^2}{16 r^2 z'^2}
\left[\frac{2}{r^2} + \frac{2}{z'^2} + \frac{r^2 - z'^2}{r^2 z'^2}\ln\frac{r^2}{z'^2}\right]
\notag \\
&\quad - \left[4 - \frac{(r^2+z'^2)^2}{8 r^2 z'^2}
+ \frac{3r^4 + 3z'^4 - 2r^2 z'^2}{16 r^4 z'^4}(\vb{r}\cdot\vb{z}')^2\right]
\int_0^\infty \frac{\dd s}{r^2 + s^2 z'^2}\ln\frac{1+s}{|1-s|},
\\
\Phi(\vb{r},\vb{z}') &= \frac{r^2 - z'^2}{(\vb{r}-\vb{z}')^2(\vb{r}+\vb{z}')^2}
\left[\ln\frac{r^2}{z'^2}\ln\frac{r^2 z'^2 (\vb{r}-\vb{z}')^4}{(r^2+z'^2)^4}
+ 2\operatorname{Li}_2\!\left(-\frac{z'^2}{r^2}\right)
- 2\operatorname{Li}_2\!\left(-\frac{r^2}{z'^2}\right)\right]
\notag \\
&\quad - \left[1 - \frac{(r^2-z'^2)^2}{(\vb{r}-\vb{z}')^2(\vb{r}+\vb{z}')^2}\right]
\left(\int_0^1 - \int_1^\infty\right)
\frac{\dd s}{(\vb{r} - s\vb{z}')^2}\ln\frac{s^2 z'^2}{r^2}.
\end{align}

Their exact Mellin transforms at zero conformal spin ($n = 0$) are
\begin{align}
\frac{1}{\pi} \int \dd^2\vb{z}' \left(\frac{z'^2}{r^2}\right)^{\gamma-1} F(\vb{r},\vb{z}')
&= F(0,\gamma)
= -\frac{\pi^2 \cos(\pi\gamma)}{(1-2\gamma)\sin^2(\pi\gamma)}
\left[3 + \frac{2 + 3\gamma(1-\gamma)}{(3-2\gamma)(1+2\gamma)}\right],
\\
\frac{1}{2\pi} \int \dd^2\vb{z}' \left(\frac{z'^2}{r^2}\right)^{\gamma-1} \Phi(\vb{r},\vb{z}')
&= -\Phi(0,\gamma) - \Phi(0,1-\gamma),
\end{align}
where
\begin{align}
\Phi(n,\gamma) &= \int_0^1 \frac{\dd\xi}{1+\xi}\,\xi^{\gamma - 1 + n/2}
\Biggl\{ \frac{\pi^2}{12} - \frac{1}{2}\psi'\!\left(\frac{n+1}{2}\right)
- \operatorname{Li}_2(\xi) - \operatorname{Li}_2(-\xi)
\notag \\
&\quad - \left[\psi(n+1) - \psi(1) + \ln(1+\xi) + \sum_{k=1}^\infty \frac{(-\xi)^k}{k+n}\right]\ln\xi
- \sum_{k=1}^\infty \frac{\xi^k}{(k+n)^2}\big[1 - (-1)^k\big] \Biggr\}.
\end{align}
Hence
\begin{equation}
\frac{\omega_{\text{DTI}}(\gamma)}{\asbar^2}
= \frac{\zeta(3)}{2} + \frac{1}{4}F(0,\gamma)
- \frac{1}{2}\big[\Phi(0,\gamma) + \Phi(0,1-\gamma)\big].
\end{equation}
At $n = 0$, the identities
\begin{equation}
\psi'\!\left(\frac{1}{2}\right) = \frac{\pi^2}{2}, \qquad
\sum_{k=1}^\infty \frac{(-\xi)^k}{k} = -\ln(1+\xi), \qquad
\sum_{k=1}^\infty \frac{\xi^k}{k^2}\big[1 - (-1)^k\big]
= \operatorname{Li}_2(\xi) - \operatorname{Li}_2(-\xi),
\end{equation}
reduce the expression $\Phi(0,\gamma)$ to
\begin{equation}
\Phi(0,\gamma) = -\int_0^1 \frac{\dd\xi}{1+\xi}\,\xi^{\gamma-1}
\left[\frac{\pi^2}{6} + 2\operatorname{Li}_2(\xi)\right].
\end{equation}
Combining all pieces yields the one-dimensional representation
\begin{align}
\frac{\omega_{\text{DTI}}(\gamma)}{\asbar^2}
&= \frac{\zeta(3)}{2}
- \frac{\pi^2 \cos(\pi\gamma)}{4(1-2\gamma)\sin^2(\pi\gamma)}
\left[3 + \frac{2 + 3\gamma(1-\gamma)}{(3-2\gamma)(1+2\gamma)}\right] + \frac{1}{2}\int_0^1 \frac{\dd\xi}{1+\xi}\big(\xi^{\gamma-1} + \xi^{-\gamma}\big)
\left[\frac{\pi^2}{6} + 2\operatorname{Li}_2(\xi)\right],
\label{eq:app-gg-full}
\end{align}
valid for $0 < \Re\gamma < 1$, with $\operatorname{Li}_2(\xi) = \sum_{m=1}^\infty \xi^m/m^2$ and $\zeta(s) = \sum_{m=1}^\infty m^{-s}$ ($\Re s > 1$).

Expanding Eq.~\eqref{eq:app-gg-full} about $\gamma \to 0$ gives
\begin{equation}
\frac{\omega_{\text{DTI}}(\gamma)}{\asbar^2}
= -\frac{11}{12\gamma^2}
+ \left(\frac{\pi^2}{12} - \frac{67}{36}\right)\frac{1}{\gamma}
+ \left[-\frac{395}{108} + \frac{11\pi^2}{72} + \frac{3}{2}\zeta(3)\right]
+ \oo{\gamma}.
\end{equation}
By using the exact reflection symmetry $\omega_{\text{DTI}}(1-\gamma) = \omega_{\text{DTI}}(\gamma)$, one finds that the expansion about $\gamma \to 1$ is
\begin{equation}
\frac{\omega_{\text{DTI}}(\gamma)}{\asbar^2}
= -\frac{11}{12(1-\gamma)^2}
+ \left(\frac{\pi^2}{12} - \frac{67}{36}\right)\frac{1}{1-\gamma}
+ \left[-\frac{395}{108} + \frac{11\pi^2}{72} + \frac{3}{2}\zeta(3)\right]
+ \oo{1-\gamma}.
\end{equation}

\section{Characteristic function $\chi(\gamma,\omega)$}
\label{app:chi}

At fixed coupling, linearizing $\pe\Sbar_{xy}(\eta) = \mathcal{F}_{\res}$ via $\Sbar_{ab} = 1 - \bar{T}_{ab}$ yields
\begin{equation}
\pe \bar{T}_{xy}(\eta) = \frac{\asbar}{2\pi} \int \dd^2\vz\,
\frac{r^2}{(\vx-\vz)^2(\vz-\vy)^2}
\big[\bar{T}_{xz}(\eta-\Delta_{xz;r}) + \bar{T}_{zy}(\eta-\Delta_{zy;r}) - \bar{T}_{xy}(\eta)\big].
\end{equation}
Inserting $\bar{T}_{ab}(\eta) = e^{\omega\eta}[(\vb{a}-\vb{b})^2 Q_0^2]^\gamma$ gives the implicit eigenvalue equation $\omega = \asbar\,\chi(\gamma,\omega)$, with
\begin{equation}
\chi(\gamma,\omega) = \frac{1}{2\pi} \int \dd^2\vz\,
\frac{r^2}{(\vx-\vz)^2(\vz-\vy)^2}
\left[\left(\frac{(\vx-\vz)^2}{r^2}\right)^\gamma e^{-\omega\Delta_{xz;r}}
+ \left(\frac{(\vz-\vy)^2}{r^2}\right)^\gamma e^{-\omega\Delta_{zy;r}} - 1\right].
\end{equation}
Writing $e^{-\omega(\delta + c)} = e^{-\omega\delta} + e^{-\omega\delta}(e^{-\omega c} - 1)$, we decompose $\chi(\gamma,\omega) = \chi_\delta(\gamma,\omega) + \chi_c(\gamma,\omega)$ into the pure $\delta$-shift part and the $c$-shift contribution.

For the pure $\delta$-shift part, subtracting the LO BFKL eigenvalue $\chi_0(\gamma) = 2\psi(1) - \psi(1-\gamma) - \psi(\gamma)$ and using the symmetry of the two daughter terms gives
\begin{align}
\chi_\delta(\gamma,\omega) - \chi_0(\gamma)
&= \frac{1}{\pi} \int \dd^2\vz\,
\frac{r^2}{(\vx-\vz)^2(\vz-\vy)^2}
\left(\frac{(\vx-\vz)^2}{r^2}\right)^\gamma
\big(e^{-\omega\delta_{xz;r}} - 1\big)
\notag \\
&= \int_0^1 \dd t\,\frac{t^{\gamma-1}}{1-t}\big(t^\omega - 1\big)
= \psi(\gamma) - \psi(\gamma+\omega),
\end{align}
where we set $t = (\vx-\vz)^2/r^2$. The azimuthal integral is 
\begin{equation}
\int_0^{2\pi}\frac{\dd\phi}{r^2 + u^2 - 2ru\cos\phi} = \frac{2\pi}{|r^2 - u^2|}
\end{equation}
and the digamma function satisfies 
\begin{equation}
\psi(z) - \psi(1) = \int_0^1 \dd t\,\frac{1 - t^{z-1}}{1-t} \quad (\Re z > 0). 
\end{equation}
Hence
\begin{equation}
\chi_\delta(\gamma,\omega) = 2\psi(1) - \psi(1-\gamma) - \psi(\gamma+\omega).
\label{eq:app-chi-delta}
\end{equation}

For the $c$-shift contribution, the same angular integration yields
\begin{align}
\chi_c(\gamma,\omega)
&= \frac{1}{\pi} \int \dd^2\vz\,
\frac{r^2}{(\vx-\vz)^2(\vz-\vy)^2}
\left(\frac{(\vx-\vz)^2}{r^2}\right)^\gamma
e^{-\omega\delta_{xz;r}}\big(e^{-\omega c_{xz;r}} - 1\big)
\notag \\
&= \int_0^1 \frac{\dd t}{1-t}\,t^{\gamma+\omega-1}\big[e^{-A_1\omega(1-t)} - 1\big]
+ \int_1^\infty \frac{\dd t}{t-1}\,t^{\gamma-1}\big[e^{-A_1\omega(1-t^{-1})} - 1\big].
\end{align}
Substituting $t \mapsto 1/t$ in the second integral shows that both terms have the form
\begin{align}
I(\alpha) &\equiv \int_0^1 \frac{\dd t}{1-t}\,t^{\alpha-1}\big[e^{-A_1\omega(1-t)} - 1\big]
= \sum_{n=1}^\infty \frac{(-A_1\omega)^n}{n!} \int_0^1 \dd t\,t^{\alpha-1}(1-t)^{n-1}
\notag \\
&= \sum_{n=1}^\infty \frac{(-A_1\omega)^n}{n!}\,\frac{\Gamma(\alpha)\Gamma(n)}{\Gamma(\alpha+n)}
= \sum_{n=1}^\infty \frac{(-A_1\omega)^n}{n}\,\frac{\Gamma(\alpha)}{\Gamma(\alpha+n)},
\label{eq:app-I-alpha}
\end{align}
for $\Re\alpha > 0$. Combining Eq.~\eqref{eq:app-chi-delta} with $\chi_c(\gamma,\omega) = I(\gamma+\omega) + I(1-\gamma)$ gives the closed-form result quoted in the main text,
\begin{equation}
\chi(\gamma,\omega) = 2\psi(1) - \psi(1-\gamma) - \psi(\gamma+\omega)
+ \sum_{n=1}^\infty \frac{(-A_1\omega)^n}{n}
\left[\frac{\Gamma(\gamma+\omega)}{\Gamma(\gamma+\omega+n)}
+ \frac{\Gamma(1-\gamma)}{\Gamma(1-\gamma+n)}\right].
\label{eq:app-chi-full}
\end{equation}

To isolate the NLO contribution of the rapidity shifts, we need the
first derivative of $\chi(\gamma,\omega)$ at $\omega=0$. For a mode
proportional to $e^{\omega\eta}$, shifting the rapidity of a daughter
dipole from $\eta$ to $\eta-\Delta_{ab;r}$ generates the factor
$e^{-\omega\Delta_{ab;r}}$. Differentiating this factor at $\omega=0$
gives $-\Delta_{ab;r}=-(\delta_{ab;r}+c_{ab;r})$, while the local
virtual term is independent of $\omega$. This is the Mellin-space
counterpart of the first-order Taylor expansion in
Appendix~\ref{app:res}, since $\partial_\eta$ acting on the mode
gives a factor of $\omega$.

At $\omega=0$, all shift factors reduce to unity, so
$\chi(\gamma,0)=\chi_0(\gamma)$. At fixed $\gamma$ with
$0<\Re\gamma<1$, the implicit equation
$\omega=\asbar\chi(\gamma,\omega)$ therefore gives
$\omega=\asbar\chi_0(\gamma)+\oo{\asbar^2}$ on the perturbative
branch. The overall factor of $\asbar$ implies that the linear term
in the $\omega$ expansion of $\chi$ contributes at NLO, while the
quadratic term first contributes at order $\asbar^3$. Substituting
the LO value of $\omega$ into the linear term gives
\begin{equation}
\begin{aligned}
\omega
&=\asbar\bigl[\chi_0(\gamma)
  +\omega\,\partial_\omega\chi(\gamma,0)+\oo{\omega^2}\bigr]=\asbar\chi_0(\gamma)
  +\asbar^2\chi_0(\gamma)\,\partial_\omega\chi(\gamma,0)
  +\oo{\asbar^3}.
\end{aligned}
\end{equation}

In Eq.~\eqref{eq:app-chi-full}, differentiating $-\psi(\gamma+\omega)$
gives the contribution $-\psi'(\gamma)$ from the $\delta$ shift.
For the $c$ shift, only the $n=1$ term in the series contributes
to the first derivative at $\omega=0$. Since this term already
contains an explicit factor of $\omega$, we can evaluate the ratios
of Gamma functions at $\omega=0$. Using
$\Gamma(\gamma+1)=\gamma\Gamma(\gamma)$, we obtain
\begin{equation}
\partial_\omega\chi(\gamma,0)
=-\psi'(\gamma)
-A_1\left(\frac{1}{\gamma}+\frac{1}{1-\gamma}\right).
\label{eq:chi-derivative}
\end{equation}
Comparing with the counterterms in Appendix~\ref{app:mellin}, we find
\begin{equation*}
\asbar^2\chi_0(\gamma)\,\partial_\omega\chi(\gamma,0)
=-\omega_\delta(\gamma)-\omega_c(\gamma).
\end{equation*}
The minus signs arise because $\omega_\delta$ and $\omega_c$
are defined as contributions to the matching remainder, in which
$\mathcal F_{\res}^{\NLO}$ is subtracted. This identity checks the
subtraction throughout the Mellin strip, including the terms
regular at both endpoints.

Finally, to determine the collinear pole residues, we now return to
Eq.~\eqref{eq:app-chi-full} and retain the full $\omega$ dependence.
We note that as $\alpha \to 0$, $-\psi(\alpha) = 1/\alpha + \oo{1}$ and $\Gamma(\alpha)/\Gamma(\alpha+n) = 1/[\alpha(n-1)!] + \oo{1}$. Thus, we can sum the following series and find
\begin{equation}
-\psi(\alpha) + I(\alpha)
= \frac{1}{\alpha}\left[1 + \sum_{n=1}^\infty \frac{(-A_1\omega)^n}{n!}\right] + \oo{1}
= \frac{e^{-A_1\omega}}{\alpha} + \oo{1}.
\end{equation}
Applying this to $\alpha = \gamma+\omega \to 0$ and $\alpha = 1-\gamma \to 0$ yields
\begin{equation}
\chi(\gamma,\omega) \simeq \frac{e^{-A_1\omega}}{\gamma+\omega} \quad (\gamma+\omega \to 0), \qquad
\chi(\gamma,\omega) \simeq \frac{e^{-A_1\omega}}{1-\gamma} \quad (\gamma \to 1),
\end{equation}
reproducing the collinear and anti-collinear limits discussed in the main text.

\section{Nonlinear matching in the ordered limits}
\label{app:nonlinear-sl-comparison}
In this section, we compare the prescription based on the rapidity shifts $c$ with the one that uses a multiplicative SL factor at fixed coupling, using the same kinematic shift $\delta$ in both cases.
In our prescription,  the additional shift $c$ acts on each daughter in the real term and leaves the virtual term unchanged. DIMST~\cite{Ducloue:2019ezk} use this $\delta$ shift and keep the SL
term at fixed order in their matching. Duclou\'e, Iancu, Soyez, and
Triantafyllopoulos (DIST)~\cite{Ducloue:2019jmy} combine it
with a factor multiplying both real and virtual terms.

\subsection{Coefficient of the DTI term in the ordered limit and the cancellation of the SL in the remainder}

Consider the splitting of a dipole $(\mathbf{x},\mathbf{y})$ into two dipoles $(\mathbf{x},\mathbf{u})$ and $(\mathbf{u},\mathbf{y})$, followed by the splitting of $(\mathbf{u},\mathbf{y})$ into two dipoles $(\mathbf{u},\mathbf{z})$ and $(\mathbf{z},\mathbf{y})$. Assume azimuthally symmetric profile at fixed $\eta$ and
take $k=|\vu-\vz|\ll h=|\vu-\vy|\ll r$. Set $t=h^2/r^2$ and
$t'=k^2/r^2$. To logarithmic accuracy, $|\vx-\vu|\simeq r$ and
$|\vz-\vy|\simeq h$. The dipole product in the DTI term becomes
\begin{equation}
 \bar S_{xu}\bigl(\bar S_{uz}\bar S_{zy}-\bar S_{uy}\bigr)
 \simeq -\bar S(r,\eta)\,\bar S(r\sqrt{t},\eta)\,\bar T(r\sqrt{t'},\eta).
 \label{eq:appF-sibling}
\end{equation}
We now check its coefficient. Define three squared-distance products,
$A=(\vx-\vu)^2(\vy-\vz)^2$, $B=(\vx-\vz)^2(\vy-\vu)^2$, and
$C=r^2 k^2$. Write $v=A/B-1$ and $w=C/B$. The expression in curly braces in
the DTI term of Eq.~\eqref{eq:app-F-tot} is
\begin{equation}
G(v,w)=-2+(2+v-4w)\frac{\ln(1+v)}{v}
+\frac{w}{1+v}\left(1+\frac{w}{v}\right)\ln(1+v)
=\frac{v^2}{6}-4w+\mathcal O(v^3,vw,w^2).
\label{eq:Gexp}
\end{equation}
We use $\ln(1+v)/v\to1$ as $v\to0$. In Eq.~\eqref{eq:appF-sibling}, we neglect corrections to
$\bar S_{xu}\simeq\bar S(r)$ and
$\bar S_{zy}\simeq\bar S(h)$ that are suppressed by powers
of $h/r$ or $k/h$. Such corrections render the intermediate
dipole integration $\int_{k^2}^{r^2}\dd h^2/h^2$
nonlogarithmic and hence do not contribute to the SL enhancement. For $q=k/h$ and the angle $\phi$ between $\vu-\vy$ and $\vz-\vu$,
$v=2q\cos\phi+\mathcal O(q^2,qh/r)$ and
$w=q^2[1+\mathcal O(h/r)]$. Using
$\langle\cos^2\phi\rangle=1/2$ gives
\begin{equation}
\left\langle\frac{G}{k^4}\right\rangle_\phi
=\frac{1}{h^2 k^2}\left[-\frac{11}{3}
+\mathcal O\!\left(\frac{k}{h},\frac{h}{r}\right)\right].
\label{eq:Gavg}
\end{equation}
The region near $\vx$ gives the same leading coefficient and
dipole product. The two angular integrations contribute $\pi^2$
when the radial variables are $h^2,k^2$. Thus the prefactor of
Eq.~\eqref{eq:appF-sibling} in units of
$\asbar^2\,\dd h^2\,\dd k^2/(h^2 k^2)$ is
$2(-11/3)/8=-11/12=-A_1$. This result is consistent with the findings of Refs.~\cite{Iancu:2015joa,Ducloue:2019ezk}.

Now let us consider the contribution from the counterterm associated with the $c$ rapidity shift. For $h<r$, the weights $\ln(h^2/r^2)$ and $\delta_{uy;r}$ in the last integral of Eq.~\eqref{eq:app-F-tot} cancel exactly. This leaves
$c_{uy;r}=A_1(1-h^2/r^2)\simeq A_1$ for $h\ll r$.
The prefactor already accounts for the shifts of both daughters
of $xy$. The splitting of $uy$ produces a small dipole when
$\vz$ approaches either $\vu$ or $\vy$. In these two regions,
$k=|\vu-\vz|$ and $k=|\vz-\vy|$, respectively.
Both regions give the kernel $1/(h^2k^2)$ and the dipole product
in Eq.~\eqref{eq:appF-sibling}. Each contributes a coefficient
$A_1\pi^2/(2\pi^2)=A_1/2$, for a total of $+A_1$.

The coefficients $-A_1$ and $+A_1$ both multiply the negative
dipole product in Eq.~\eqref{eq:appF-sibling}. Thus, in the
equation for $\Sbar_{xy}$, their sum in the same units is
\begin{equation}
   \underbrace{A_1\Sbar(r)\Sbar(h)\bar T(k)}_{\text{fixed-order DTI term}}
 \quad \underbrace{-A_1\Sbar(r)\Sbar(h)\bar T(k)}_{c\ \text{counterterm}}
 =0 . 
\end{equation}
This nonlinear cancellation holds for any value of $\Sbar(h)$ at logarithmic
accuracy.

\subsection{Comparison with the multiplicative factor}

We next compare the SL terms generated by expanding the two
resummation operators, before subtraction. For the multiplicative prescription, we adopt the normalization of
Ref.~\cite[Eq.~(9)]{Iancu:2015joa}. The factor multiplying the
real and virtual terms is $\exp\!\left[-\asbar A_1\left|\ln\frac{r^2}{\bar z^2}\right|\right]$ with $\bar z=\min\{|\vx-\vz|,|\vz-\vy|\}$. For $k=\bar z\ll r$, its first-order term
$-\asbar A_1\ln(r^2/k^2)$ multiplies the LO bracket
$-\Sbar(r)\bar T(k)$. We can write
$\ln(r^2/k^2)=\int_{k^2}^{r^2}\dd h^2/h^2$.
Here $h$ is just an integration variable. Since the parent splits
only once, there is no intermediate dipole to supply a factor $\Sbar(h)$.

The multiplicative factor acts
on a single splitting of the parent. Its logarithm can be written as
$\ln(1/t')=\int_{t'}^1\dd t/t$, with unit weight for the intermediate
dipole. At ordered accuracy both prescriptions integrate over
$0<t'<t<1$, giving
\begin{equation}
 \left.\partial_\eta\bar S_{xy}\right|_{\rm SL}
 \simeq \bar\alpha_s^2 A_1\,\bar S(r)
 \int_0^1\frac{dt}{t}\int_0^t\frac{dt'}{t'}\,\bar T(r\sqrt{t'})
 \begin{cases}
  1 & \text{(DIST multiplicative weight)},\\
  \bar S(r\sqrt{t}) & \text{(daughter shift $\delta+c$)}.
 \end{cases}
 \label{eq:appF-ordered}
\end{equation}
For the shift, the minus sign from expanding the delay reverses
the sign in Eq.~\eqref{eq:appF-sibling}. For the multiplicative factor,
its negative first-order coefficient multiplies the negative LO
dipole bracket.

As a check within this ordered approximation, take a power profile
over $0<t\leq1$ at a fixed rapidity,
\begin{equation}
 \bar T(r\sqrt{t},\eta)=T_0\,t^\gamma,\qquad
 T_0=\bar T(r,\eta),\qquad 0<T_0<1,\quad 0<\gamma<1 .
 \label{eq:appF-profile}
\end{equation}
The inner integral in Eq.~\eqref{eq:appF-ordered} is $T_0t^\gamma/\gamma$.
For the daughter shift, the remaining integral carries the factor
$\bar S(r\sqrt t)=1-T_0t^\gamma$. Thus
\begin{equation}
 \left.\partial_\eta\bar S_{xy}\right|_{\rm SL}^{\rm DIST}
 \simeq \bar\alpha_s^2 A_1(1-T_0)\frac{T_0}{\gamma^2},
 \qquad
 \left.\partial_\eta\bar S_{xy}\right|_{\rm SL}^{\delta+c}
 \simeq \bar\alpha_s^2 A_1(1-T_0)
        \frac{T_0-T_0^2/2}{\gamma^2}.
 \label{eq:appF-power-result}
\end{equation}
At first order in $T_0$, both prescriptions give the same double
pole. At $T_0=1/2$, the shift gives three quarters of the multiplicative
correction.
This ratio applies to the ordered terms in
Eq.~\eqref{eq:appF-ordered}. If both prescriptions are matched to
the same fixed-order equation, they agree through NLO in the formal
kernel expansion. The difference between the two resummed terms
then enters their respective remainders with the opposite sign.

For $r^2Q_s^2\gg1$, even dipoles much smaller than the parent
can be strongly absorbed. Consider the ordered region
$1/Q_s<r\sqrt{t'}<r\sqrt{t}<r$, where both the smallest and
the intermediate dipoles are in the saturation regime. In the
sharp saturation approximation, we have
$\bar T(r\sqrt{t'})\simeq1$ and $\Sbar(r\sqrt{t})\simeq0$.
Thus, the factor $\Sbar(r\sqrt{t})$ suppresses the contribution
from this region in the rapidity-shift prescription. In the
multiplicative prescription, this factor is absent, leaving
both transverse integrations logarithmic. Upon subtraction,
this gives an additional contribution to the matching remainder,
\begin{equation*}
-\asbar^2 A_1\Sbar(r)
\int_{1/(r^2Q_s^2)}^1\frac{\dd t}{t}
\int_{1/(r^2Q_s^2)}^t\frac{\dd t'}{t'}
=-\frac{1}{2}\asbar^2 A_1\Sbar(r)\ln^2(r^2Q_s^2).
\end{equation*}
The factor $1/2$ follows from the ordering $t'<t$. Comparing with the LO result in deep saturation $-\asbar \Sbar(r) \ln(r^2Q_s^2)$, the relative correction is approximately a SL, $\tfrac{1}{2}\asbar A_1\ln(r^2Q_s^2)$.

At the opposite
endpoint $\gamma\to1$, both daughters are larger than the parent. For a
saturated parent, the emission measure falls as $r^2\,d z^2/z^4$ at large
size $z$, so this region supplies no additional saturation logarithm.

\section{Numerical Results}
\label{app:num}
Following Ref.~\cite{Lappi:2016fmu}, we use the running coupling
\begin{equation}
  \asbar(r^2) = \left\{\bar b\,\ln\!\left[\left(\frac{\mu_0^2}{\Lambda^2}\right)^{1/c_{\mathrm{IR}}}
  + \left(\frac{4e^{-2\gamma_E}}{r^2\Lambda^2}\right)^{1/c_{\mathrm{IR}}}\right]^{c_{\mathrm{IR}}}\right\}^{-1},
  \qquad \bar b = \frac{11N_c - 2N_f}{12N_c},
  \label{eq:running-coupling}
\end{equation}
with $\mu_0/\Lambda = 2.5$ and $Q_{s,0}/\Lambda = 5$. The parameter
$c_{\mathrm{IR}} = 0.2$ controls how sharply the coupling crosses over from the running to the
frozen regime. At small $r$ it reduces to the one-loop coupling at the scale $\mu^2 = 4e^{-2\gamma_E}/r^2$,
and for $r \gtrsim 2/Q_{s,0}$ it freezes at $\asbar = 1/[\bar b\ln(\mu_0^2/\Lambda^2)]$. All
$\oo{\asbar^2}$ terms of the remainder are evaluated with $\asbar^2(r^2)$ of the parent dipole. We define the saturation scale $Q_s(\eta)$ through
\begin{equation}
\Sbar\big(r = \sqrt{2}/Q_s(\eta),\, \eta\big) = e^{-1/2},
\label{eq:Qs-def}
\end{equation}
and the saturation exponent as 
\begin{equation}
\lambda_s(\eta) \equiv \dd \ln Q_s^2(\eta) / \dd \eta.
\end{equation}
The shape of the amplitude is characterized by the effective anomalous dimension
\begin{equation}
  \gamma_s(r, \eta) \equiv \frac{\partial \ln \bar{T}(r, \eta)}{\partial \ln r^2}
  = \frac{1}{2}\frac{\partial \ln \bar{T}}{\partial \xi}.
\end{equation}

The initial saturation scale is $Q_{s,0} \equiv Q_s(0)$. All three initial conditions below are normalized such that they share the same $Q_{s,0}$.

\begin{itemize}
\item McLerran--Venugopalan (MV)~\cite{McLerran:1993ni, Albacete:2009fh}
\begin{equation}
  \Sbar_{\mathrm{MV}}(r) = \exp\!\left[-\frac{r^2 Q_0^2}{4}\,
  \ln\!\left(\frac{1}{r\Lambda} + e\right)\right],
  \qquad
  Q_0^2 = \frac{Q_{s,0}^2}{\ln\!\big[Q_{s,0}/(\sqrt{2}\,\Lambda) + e\big]}.
\end{equation}
\item Golec-Biernat--W\"usthoff (GBW)~\cite{Golec-Biernat:1998zce}
\begin{equation}
  \Sbar_{\mathrm{GBW}}(r) = \exp\!\left(-\frac{r^2 Q_{s,0}^2}{4}\right)
\end{equation}
\item Iancu--Itakura--Munier (IIM)~\cite{Iancu:2003ge}
\begin{equation}
  \Sbar_{\mathrm{IIM}}(r) =
  \begin{cases}
    1 - N_0 \left(\dfrac{r Q}{2}\right)^{2\gamma_s}, & r Q \le 2, \\[8pt]
    \exp\!\big[-A \ln^2(B\, r Q)\big], & r Q > 2,
  \end{cases}
\end{equation}
with $N_0 = 0.7$ and $\gamma_s = 0.6275$. The coefficients
\begin{equation}
  A = -\frac{N_0^2 \gamma_s^2}{(1-N_0)^2 \ln(1-N_0)}, \qquad
  B = \frac{1}{2}\,(1-N_0)^{-(1-N_0)/(N_0\gamma_s)}
\end{equation}
make $\Sbar_{\mathrm{IIM}}$ and its first derivative continuous at $rQ = 2$. The scale $Q$ is
fixed by Eq.~\eqref{eq:Qs-def},
\begin{equation}
  Q = \sqrt{2}\left(\frac{1 - e^{-1/2}}{N_0}\right)^{1/(2\gamma_s)} Q_{s,0} \simeq 0.8936\,Q_{s,0},
\end{equation}
giving $A \simeq 1.781$ and $B \simeq 1.138$.
\end{itemize}

We solve the equation on a uniform grid in $\xi = \ln(rQ_{s,0})$, $\xi \in [-20, 4]$, with spacing $\Delta\xi = 0.025$, and step in $\eta$ with the second-order Heun scheme, $\Delta\eta = 0.04$. Outside the grid we set $\Sbar = 1$ for $\xi < -20$ and $\Sbar = 0$ for $\xi > 4$. Off-grid values are obtained by linear interpolation. Whenever $\eta - \Delta < 0$, we use the initial condition, i.e. constant past $\Sbar(\eta - \Delta) = \Sbar( 0)$. In the two-dimensional integrals over $\vz$ we use the symmetry under the exchange of the two daughter dipoles to restrict to $|\vx - \vz| \le |\vz - \vy|$, and parametrize $\vz$ by the polar angle and logarithmic size ratio $\ln(|\vx - \vz|/r) \in [-12, 8]$. The nested counterterm integrals use the same two-dimensional quadrature at both levels. The DTI and quark DTI terms are four-dimensional integrals over $\vu$ and $\vz$. We therefore evaluate them with quasi-Monte Carlo (QMC) integration. We parametrize $\vu$ and $\vz$ by the logarithmic size ratios and two polar angles, and sample this four-dimensional box with $2^{17}$ points of a Sobol sequence.

\begin{figure}[!htbp]
  \centering
  \includegraphics[width=0.5\columnwidth]{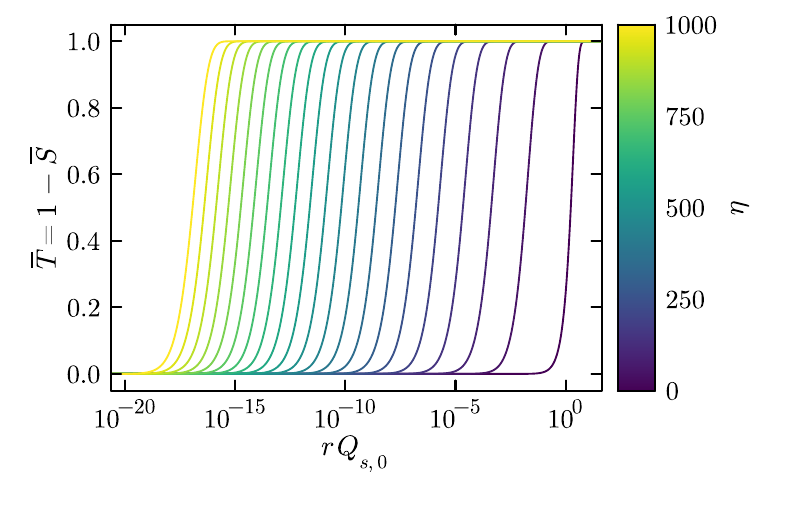}
  \caption{Evolution of $\bar{T} = 1 - \Sbar$ from $\eta = 0$ to $\eta = 1000$
  for the full resummed NLO BK equation with
  the MV initial condition, demonstrating its stability. The grid is extended to $\xi \in [-70,4]$.}
  \label{fig:evolution1000}
\end{figure}

\begin{figure}[!htbp]
  \centering
  \includegraphics[width=\textwidth]{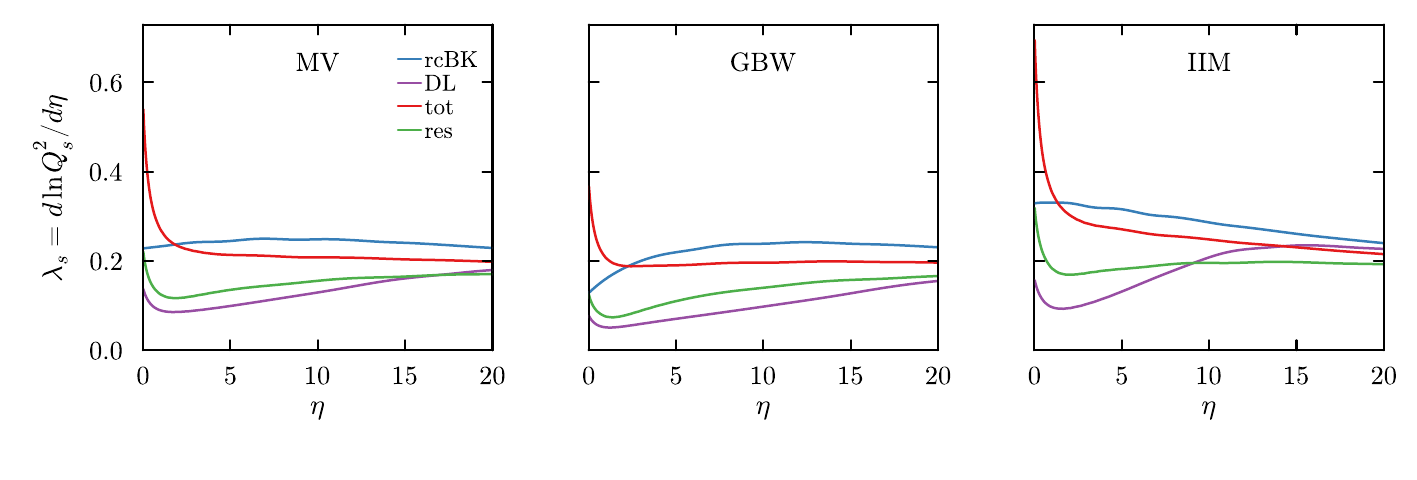}
  \caption{Saturation exponent $\lambda_s = \dd\ln Q_s^2/\dd\eta$ for the MV , GBW,
  and IIM initial conditions. Shown are rcBK, DL ($\pe \Sbar = \mathcal F_\mathrm{tot}$ with $c_{ab;r} \equiv 0$), tot ($\pe \Sbar = \mathcal F_\mathrm{tot}$), and res ($\pe\Sbar = \mathcal{F}_{\res}$).}
  \label{fig:lambda-s-res}
\end{figure}

\begin{figure}[!htbp]
  \centering
  \includegraphics[width=\textwidth]{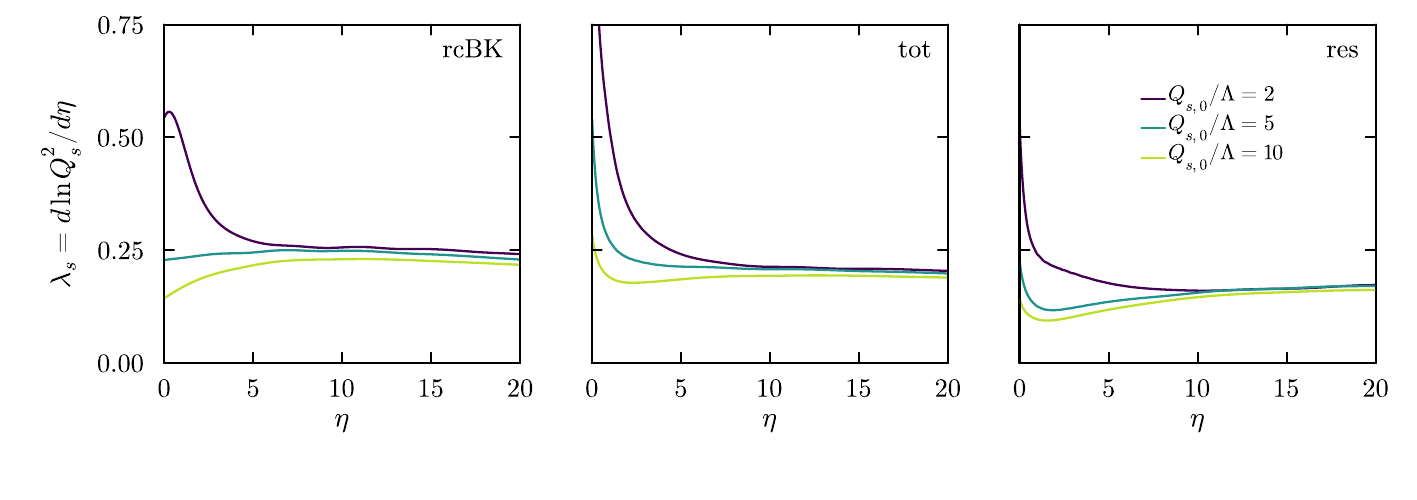}
  \caption{Saturation exponent $\lambda_s = \dd \ln Q_s^2/ \dd\eta$ for the MV initial condition at
  $Q_{s,0}/\Lambda = 2, 5, 10$.}
  \label{fig:qs0_lambda}
\end{figure}

\begin{figure}[!htbp]
  \centering
  \includegraphics[width=\textwidth]{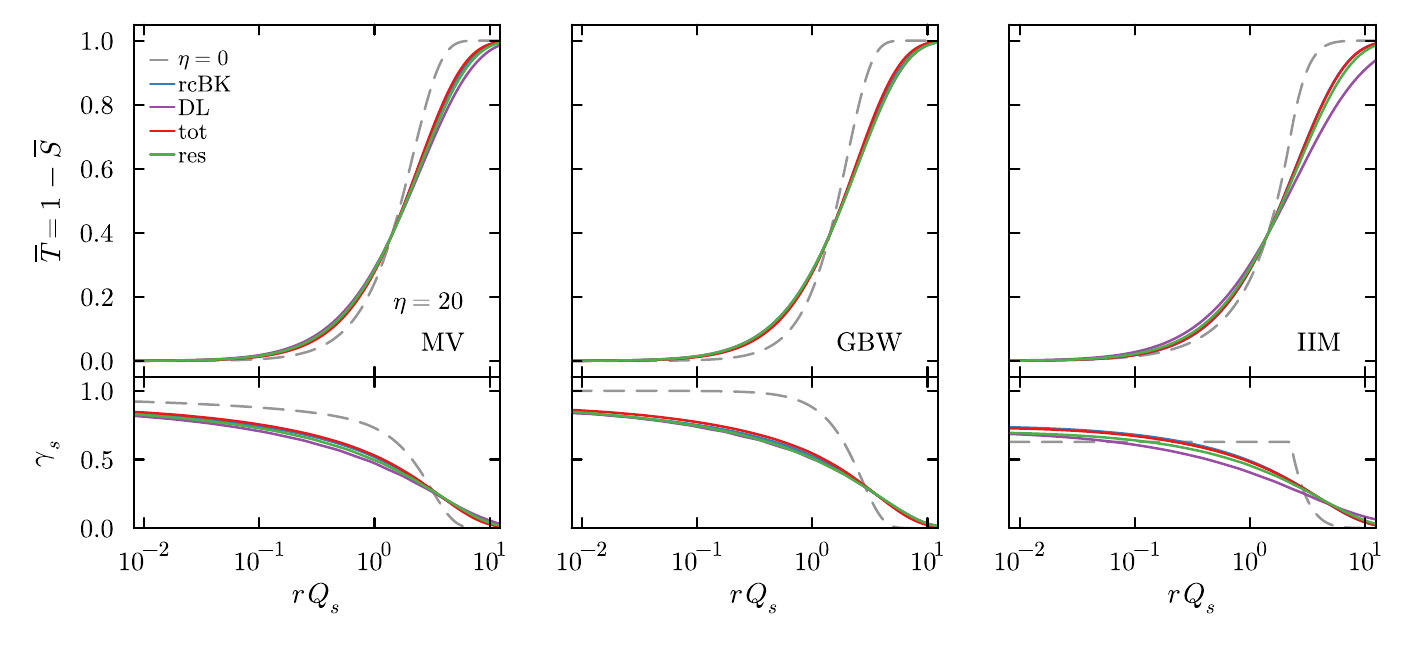}
  \caption{Amplitude $\bar{T} = 1 - \Sbar$ and effective anomalous dimension
  $\gamma_s = \partial\ln\bar{T}/\partial\ln r^2$ versus $rQ_s(\eta)$ at $\eta = 20$
  for the MV, GBW, and IIM initial conditions.}
  \label{fig:shape-res}
\end{figure}

The evolution remains numerically stable up to \(\eta=1000\)
(Fig.~\ref{fig:evolution1000}). In Fig.~\ref{fig:lambda-s-res},
comparing ``tot'' with ``DL'' and ``res'' isolates the effects of SL resummation and the NLO remainder on the saturation exponent
\(\lambda_s\), respectively. The sensitivity of \(\lambda_s\) to
the choice of initial saturation scale \(Q_{s,0}\) weakens as
rapidity and \(Q_{s,0}\) increase (Fig.~\ref{fig:qs0_lambda}). For reference,
phenomenological fits to HERA data typically yield saturation
exponents $\lambda_s$ in the range \(0.2\)--\(0.3\). Plotting $\bar T$ and $\gamma_s$ as functions of $rQ_s(\eta)$ isolates changes in the shape of the evolved amplitudes from the growth of $Q_s$ (Fig.~\ref{fig:shape-res}).

\section{Extension to $N_f \neq 0$}
\label{app:nf}

We work in the large-$N_c$ and $N_f$ limit. For $N_f$ massless quark flavors, the fixed-order NLO BK equation
in target rapidity is~\cite{Balitsky:2007feb,Lappi:2016fmu}
\begin{align}
\pe \Sbar_{xy}(\eta)
&= \frac{\asbar}{2\pi} \int \dd^2\vz\,
\frac{(\vx-\vy)^2}{(\vx-\vz)^2(\vz-\vy)^2}
\Biggl\{ 1 + \asbar \Biggl[
\bar{b}\ln\big((\vx-\vy)^2\mu^2\big)
- \bar{b}\,\frac{(\vx-\vz)^2 - (\vz-\vy)^2}{(\vx-\vy)^2}
\ln\frac{(\vx-\vz)^2}{(\vz-\vy)^2}
\notag \\
&\qquad + \frac{67}{36} - \frac{\pi^2}{12} - \frac{5 N_f}{18 N_c}
- \frac{1}{2}\ln\frac{(\vx-\vz)^2}{(\vx-\vy)^2}
\ln\frac{(\vz-\vy)^2}{(\vx-\vy)^2}
\Biggr] \Biggr\}
\big[\Sbar_{xz}(\eta)\Sbar_{zy}(\eta) - \Sbar_{xy}(\eta)\big]
\notag \\
&\quad + \frac{\asbar^2}{8\pi^2}
\int \frac{\dd^2\vu\,\dd^2\vz}{(\vu-\vz)^4}
\Biggl\{ -2
+ \frac{(\vx-\vu)^2(\vy-\vz)^2 + (\vx-\vz)^2(\vy-\vu)^2 - 4(\vx-\vy)^2(\vu-\vz)^2}
{(\vx-\vu)^2(\vy-\vz)^2 - (\vx-\vz)^2(\vy-\vu)^2}
\ln\frac{(\vx-\vu)^2(\vy-\vz)^2}{(\vx-\vz)^2(\vy-\vu)^2}
\notag \\
&\qquad + \frac{(\vx-\vy)^2(\vu-\vz)^2}{(\vx-\vu)^2(\vy-\vz)^2}
\Biggl[ 1 + \frac{(\vx-\vy)^2(\vu-\vz)^2}
{(\vx-\vu)^2(\vy-\vz)^2 - (\vx-\vz)^2(\vy-\vu)^2} \Biggr]
\ln\frac{(\vx-\vu)^2(\vy-\vz)^2}{(\vx-\vz)^2(\vy-\vu)^2}
\Biggr\}
\notag \\
&\qquad \times
\big[\Sbar_{xu}(\eta)\Sbar_{uz}(\eta)\Sbar_{zy}(\eta)
- \Sbar_{xu}(\eta)\Sbar_{uy}(\eta)\big]
\notag \\
&\quad + \frac{\asbar^2}{8\pi^2}\frac{N_f}{N_c}
\int \frac{\dd^2\vu\,\dd^2\vz}{(\vu-\vz)^4}
\Biggl\{ 2
- \frac{(\vx-\vu)^2(\vy-\vz)^2 + (\vx-\vz)^2(\vy-\vu)^2 - (\vx-\vy)^2(\vu-\vz)^2}
{(\vx-\vu)^2(\vy-\vz)^2 - (\vx-\vz)^2(\vy-\vu)^2}
\ln\frac{(\vx-\vu)^2(\vy-\vz)^2}{(\vx-\vz)^2(\vy-\vu)^2}
\Biggr\}
\notag \\
&\qquad \times
\big[\Sbar_{xz}(\eta)\Sbar_{uy}(\eta) - \Sbar_{xu}(\eta)\Sbar_{uy}(\eta)\big]
\notag \\
&\quad + \frac{\asbar^2}{2\pi^2} \int \dd^2\vu\,\dd^2\vz\,
\frac{(\vx-\vy)^2}{(\vx-\vu)^2(\vu-\vz)^2(\vz-\vy)^2}
\ln\frac{(\vu-\vy)^2}{(\vx-\vy)^2}
\big[\Sbar_{xu}(\eta)\Sbar_{uz}(\eta)\Sbar_{zy}(\eta)
- \Sbar_{xu}(\eta)\Sbar_{uy}(\eta)\big]
+ \oo{\asbar^3}.
\label{eq:app-nf-FO}
\end{align}

Compared with the pure-glue equation in Appendix~\ref{app:matched}, including
$N_f$ massless quark flavors modifies the equation in a few straightforward
ways. First, the beta-function coefficient becomes
$\bar{b} = \frac{11 N_c - 2 N_f}{12 N_c} = \frac{11}{12} - \frac{N_f}{6 N_c}$,
and the constant term shifts from
$\frac{67}{36} - \frac{\pi^2}{12}$ to
$\frac{67}{36} - \frac{\pi^2}{12} - \frac{5 N_f}{18 N_c}$. While the
single-logarithmic coefficient is
$A_1= \frac{11}{12} + \frac{N_f}{6 N_c^3}$, the quark correction is
suppressed in the large-$N_c$ limit, so
$A_1 = 11/12$ remains unchanged. 

\begin{figure}[!htbp]
  \centering
  \includegraphics[width=0.5\columnwidth]{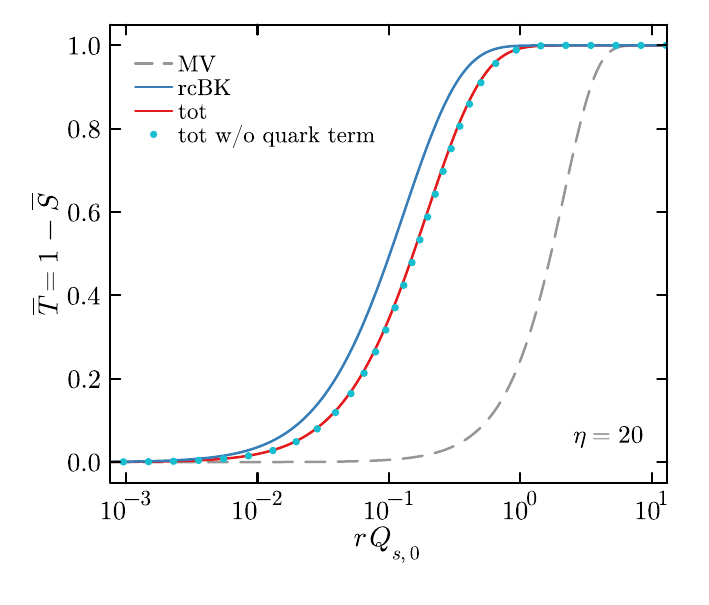}
  \caption{Comparison of $\bar{T} = 1 - \Sbar$ at $\eta = 20$ for $N_f = 3$; 
  tot w/o quark term is the same as tot while keeping the $N_f$ dependence of $\bar b$ and the finite constant.}
  \label{fig:comparison-nf3}
\end{figure}

\begin{figure}[!htbp]
  \centering
  \includegraphics[width=\textwidth]{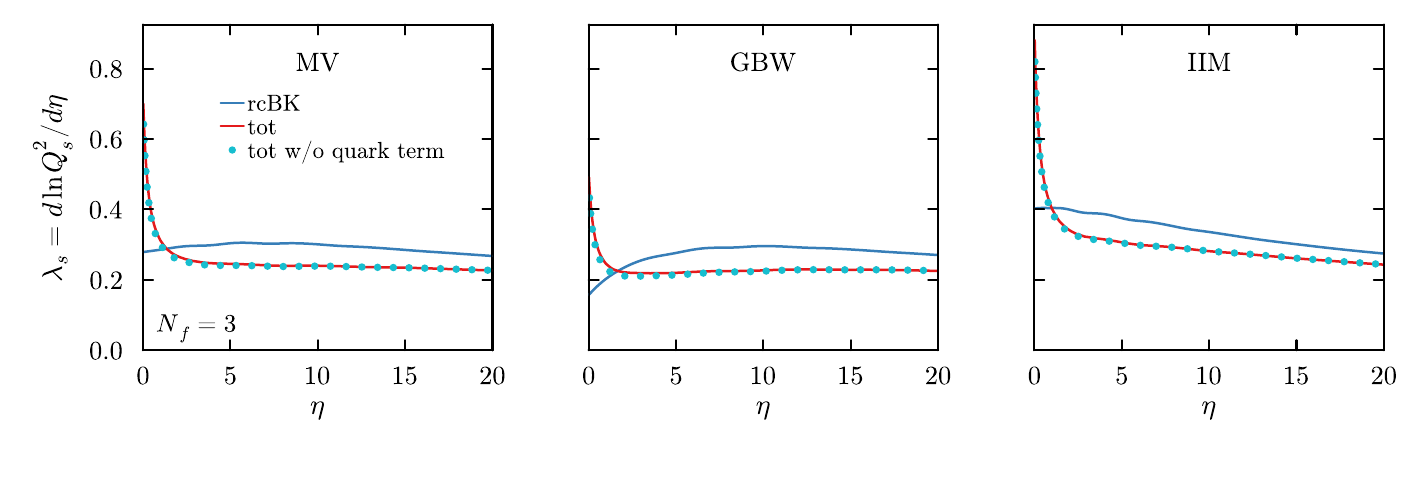}
  \caption{Saturation exponent $\lambda_s = \dd\ln Q_s^2/\dd\eta$ for the MV , GBW,
  and IIM initial conditions.}
  \label{fig:lambda-s-nf3}
\end{figure}

\begin{figure}[!htbp]
  \centering
  \includegraphics[width=\textwidth]{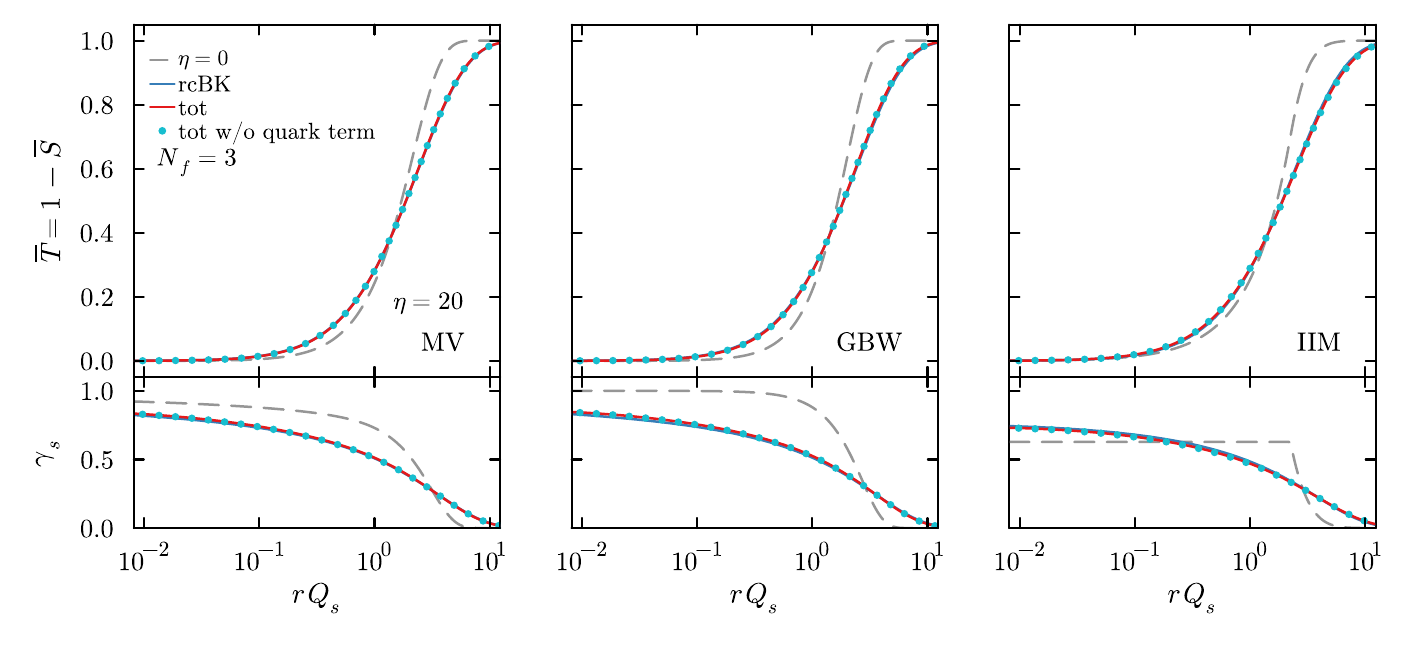}
  \caption{Amplitude $\bar{T} = 1 - \Sbar$ and effective anomalous dimension
  $\gamma_s = \partial\ln\bar{T}/\partial\ln r^2$ versus $rQ_s(\eta)$ at $\eta = 20$
  for the MV, GBW, and IIM initial conditions.}
  \label{fig:shape-nf3}
\end{figure}

An explicit quark-antiquark DTI term (the third term in
Eq.~\eqref{eq:app-nf-FO}) appears, which is not enhanced by any large
logarithm and requires no resummation. Upon linearization,
\begin{equation}
\bar S_{xz}\bar S_{uy}-\bar S_{xu} \bar S_{uy} \simeq \bar T_{xu}-\bar T_{xz}
\end{equation}
which is antisymmetric under $\vu \leftrightarrow \vz$, whereas its kernel is symmetric. Therefore, this term vanishes identically after linearization, consistent with Refs.~\cite{Iancu:2015joa, Ducloue:2019ezk}. As shown in Figs.~\ref{fig:comparison-nf3}, \ref{fig:lambda-s-nf3}, and \ref{fig:shape-nf3}, the contribution of this term is negligible.

Therefore, the resummation operator $\mathcal{F}_{\res}$ retains the exact
same form as in Eq.~\eqref{eq:app-F-res} with identical rapidity shifts
$\delta_{ab;r}$ and $c_{ab;r}$ using $A_1 = 11/12$ and with
$\bar{b} = \frac{11}{12} - \frac{N_f}{6 N_c}$ in the running coupling
$\asbar(r^2)$. The complete matched NLO BK equation for $N_f \neq 0$ simply
updates $\bar{b}$ in $\mathcal{F}_{\res}$, shifts the finite one-gluon constant
in the remainder, and adds the fixed-order quark term, with everything else
unchanged. The result is 
\begin{align}
\pe \Sbar_{xy}(\eta)
&= \int \dd^2\vz\, K_{\mathrm{rc}}^{\mathrm{Bal}}(\vx,\vy,\vz)
\big[\Sbar_{xz}(\eta-\Delta_{xz;r})\Sbar_{zy}(\eta-\Delta_{zy;r}) - \Sbar_{xy}(\eta)\big]
\notag \\
&\quad + \frac{\asbar^2}{2\pi} \int \dd^2\vz\,
\frac{(\vx-\vy)^2}{(\vx-\vz)^2(\vz-\vy)^2}
\Biggl[\frac{67}{36} - \frac{\pi^2}{12} - \frac{5 N_f}{18 N_c}
- \frac{1}{2}\ln\frac{(\vx-\vz)^2}{(\vx-\vy)^2}
\ln\frac{(\vz-\vy)^2}{(\vx-\vy)^2}\Biggr]
\notag \\
&\qquad \times \big[\Sbar_{xz}(\eta)\Sbar_{zy}(\eta) - \Sbar_{xy}(\eta)\big]
\notag \\
&\quad + \frac{\asbar^2}{8\pi^2}
\int \frac{\dd^2\vu\,\dd^2\vz}{(\vu-\vz)^4}
\Biggl\{ -2
+ \frac{(\vx-\vu)^2(\vy-\vz)^2 + (\vx-\vz)^2(\vy-\vu)^2 - 4(\vx-\vy)^2(\vu-\vz)^2}
{(\vx-\vu)^2(\vy-\vz)^2 - (\vx-\vz)^2(\vy-\vu)^2}
\ln\frac{(\vx-\vu)^2(\vy-\vz)^2}{(\vx-\vz)^2(\vy-\vu)^2}
\notag \\
&\qquad + \frac{(\vx-\vy)^2(\vu-\vz)^2}{(\vx-\vu)^2(\vy-\vz)^2}
\Biggl[ 1 + \frac{(\vx-\vy)^2(\vu-\vz)^2}
{(\vx-\vu)^2(\vy-\vz)^2 - (\vx-\vz)^2(\vy-\vu)^2} \Biggr]
\ln\frac{(\vx-\vu)^2(\vy-\vz)^2}{(\vx-\vz)^2(\vy-\vu)^2}
\Biggr\}
\notag \\
&\qquad \times
\big[\Sbar_{xu}(\eta)\Sbar_{uz}(\eta)\Sbar_{zy}(\eta)
- \Sbar_{xu}(\eta)\Sbar_{uy}(\eta)\big]
\notag \\
&\quad + \frac{\asbar^2}{8\pi^2}\frac{N_f}{N_c}
\int \frac{\dd^2\vu\,\dd^2\vz}{(\vu-\vz)^4}
\Biggl\{ 2
- \frac{(\vx-\vu)^2(\vy-\vz)^2 + (\vx-\vz)^2(\vy-\vu)^2 - (\vx-\vy)^2(\vu-\vz)^2}
{(\vx-\vu)^2(\vy-\vz)^2 - (\vx-\vz)^2(\vy-\vu)^2}
\ln\frac{(\vx-\vu)^2(\vy-\vz)^2}{(\vx-\vz)^2(\vy-\vu)^2}
\Biggr\}
\notag \\
&\qquad \times
\big[\Sbar_{xz}(\eta)\Sbar_{uy}(\eta) - \Sbar_{xu}(\eta)\Sbar_{uy}(\eta)\big]
\notag \\
&\quad + \frac{\asbar^2}{2\pi^2} \int \dd^2\vu\,\dd^2\vz\,
\frac{(\vx-\vy)^2}{(\vx-\vu)^2(\vu-\vz)^2(\vz-\vy)^2}
\Biggl[\ln\frac{(\vu-\vy)^2}{(\vx-\vy)^2} + \delta_{uy;r} + c_{uy;r}\Biggr]
\notag \\
&\qquad \times
\big[\Sbar_{xu}(\eta)\Sbar_{uz}(\eta)\Sbar_{zy}(\eta)
- \Sbar_{xu}(\eta)\Sbar_{uy}(\eta)\big].
\label{eq:app-nf-tot}
\end{align}

At $N_f=3$, we compare solutions with and without the quark DTI term,
keeping all other $N_f$ dependence fixed. Figure~\ref{fig:comparison-nf3}
shows that the two amplitudes nearly coincide at $\eta=20$ for the MV
initial condition. For all three initial conditions, the effect on the
saturation exponent $\lambda_s$ (Fig.~\ref{fig:lambda-s-nf3}) and the
shape of the amplitude (Fig.~\ref{fig:shape-nf3}) is negligible.

\end{document}